# Defect-Activated Strong Reverse Saturable Absorption in $Nd^{3+}$-Doped ZnO–rGO: Role of Defect States and Excited State Absorption Processes

Wasif Rahman[1,†,] Pulak Das Gupta[1,†,*], Md Kamal Uddin[1,†,*], Md Thouhidur Rashid[1], Suptajoy Barua[1], Mahmud All Islam[1],Harinarayan Das[2], Md Wahadoszamen[1], Ishtiaque M. Syed[1]

[1] Department of Physics, University of Dhaka, Dhaka-1000, Bangladesh

[2] Materials Science Division, Atomic Energy Centre, Bangladesh

[†] These authors contributed equally to this work

* Corresponding author: kamal@du.ac.bd; pulak2021@du.ac.bd

## ABSTRACT

$Nd^{3+}$-doped ZnO–rGO nanocomposites with varying $Nd^{3+}$ doping concentrations were synthesized and systematically investigated to uncover the role of defect engineering and electronic structure modulation on their nonlinear optical (NLO) properties. XRD, Raman, FTIR, and XPS analyses confirmed successful incorporation of $Nd^{3+}$ into the ZnO lattice, strong interfacial interaction between ZnO and rGO, and substantial defect generation with optimum $Nd^{3+}$ concentration. UV–Vis absorption spectroscopy revealed a pronounced red shift and significant band-gap narrowing from 3.60 eV for pristine ZnO to 2.57 eV for 1.0% Nd–ZnO–rGO. Furthermore, density functional theory (DFT) calculations demonstrated substantial modification of the electronic density of states, including the emergence of Nd-induced localized states near the Fermi level, in excellent agreement with the experimentally observed band-gap reduction. The NLO response was examined using the open-aperture (OA) Z-scan technique under continuous-wave (CW) excitation at a 650 nm wavelength. Pristine ZnO exhibited negligible nonlinear absorption, whereas ZnO–rGO displayed strong reverse saturable absorption (RSA) arising from efficient interfacial charge transfer and enhanced excited-state absorption (ESA). Optimum Nd incorporation significantly strengthened the nonlinear response through defect-assisted ESA, free-carrier absorption, and thermally induced carrier dynamics. Among all compositions, the 0.4% Nd–ZnO–rGO nanocomposite showed the highest nonlinear absorption, nearly an order of magnitude higher than ZnO–rGO. The strong agreement between experimental observations and DFT results establishes a clear electronic structure and defect-dependent enhancement of nonlinear absorption, demonstrating that controlled rare-earth doping combined with graphene hybridization provides an effective strategy for engineering advanced nonlinear optical materials for photonic and optical-limiting applications.

## 1. Introduction

As the demand for high transmittance at low laser intensities increases, Zinc oxide (ZnO), a wide-band-gap semiconductor (≈3.3 eV) with a large exciton binding energy (≈60 meV), has emerged as a promising material for optoelectronic, spintronic [1], photocatalytic [2], sensing, ultraviolet light-emitting [3], and photonic device applications [4,5]. As with many materials, the dominant absorption process in ZnO is two-photon absorption (TPA) or possibly n-photon absorption (nPA) [6]. Intrinsic defects can drastically enhance absorption by increasing the ESA cross-section, thereby influencing nonlinearity in ZnO [7]. Intrinsic defects such as oxygen vacancies and zinc interstitials introduce localized electronic states within the band gap, significantly affecting carrier dynamics and light–matter interactions [7,8]. Defect-mediated ESA has been identified as a critical factor governing the NLO response of ZnO-based systems [9]. Nonstoichiometric ZnO is inherently an n-type semiconductor; thus, appropriate doping can modulate the band-gap energy and optimize its performance for photonic applications [10]. Moreover, dopants can either segregate at different nanostructure surfaces or incorporate into the lattice, or both, leading to the formation of cationic vacancies and other defect states [7,10]. Doping with metallic ions such as $Nd^{3+}$, $Zr^{4+}$, and $Co^{3+}$ can induce new types of defect structures within the host lattice [5,10,11]. In particular, rare-earth (RE) doping represents an effective approach for tailoring the electronic and optical properties of ZnO nanostructures. RE ions possess unique magnetic, electrochemical, conductive, and luminescent properties arising from electronic transitions within their partially filled 4f/5d orbitals. These characteristics make controlled RE-doped ZnO systems especially attractive, as properties such as ferromagnetism and luminescence can be tuned at room temperature. The f–f and f–d electronic transitions of RE ions yield sharp emission lines with high color purity [12]. Among the rare-earth elements, neodymium (Nd) is widely utilized in high-power laser systems and has demonstrated significant relevance in inertial confinement fusion research [13]. Incorporation of $Nd^{3+}$ ions into the ZnO lattice can introduce localized 4f/5d electronic states, modify the band structure, and promote defect formation, thereby influencing carrier trapping and recombination dynamics [14,15]. These changes may facilitate ESA and contribute to the observed RSA, consistent with ESA-mediated RSA reported in other rare-earth-doped ZnO systems [15]. However, the intrinsic NLO responses in most materials are typically weak due to their perturbative nature [16]. This requires a high-power laser to achieve sufficient TPA or even ESA to observe the desired RSA effect.

Typical examples of materials that show a prominent ESA effect in the low-intensity range are carbon-based materials such as fullerenes, reduced graphene oxide (rGO), and graphene oxide (GO). [17,18]. Among these, rGO(GO), a thin layer of graphite with nonuniform oxygen-containing functional groups, is effective because it can resolve the zero-band-gap limitation of pristine graphene [19–21]. The ESA of rGO(GO) is characterized by the presence of σ states from sp3-bonded carbons with oxygen that disrupt π states from the sp2 carbon sites [19,21]. Enhancing the ESA of rGO(GO) nanosheets is a promising approach to accomplishing stronger and more efficient light-matter interactions for applications such as all-optical deterministic quantum logic and limiting at the nanoscale. Many efforts have been made to improve the ESA of rGO(GO) in the visible-to-IR region, for instance by modifying the electronic and chemical structure through functionalization [19,20,22]. Nevertheless, the enhancements were not at the desired level. Recent studies have shown that attaching metal (Ag or Au) or semiconducting (ZnO) nanoparticles onto GO can enhance the ESA [23–25]. It has been demonstrated that the intrinsic nonlinearity of a material can be markedly enhanced through charge transfer by creating hybrids of charge-donating and charge-accepting materials [26,27]. Therefore, a combination of optimum Nd doped ZnO with a GO nanocomposite can be a reasonable approach to use this RSA originating from the dominating ESA effect in the low-power visible spectrum range.

Under continuous-wave (CW) laser excitation, nonlinear absorption may arise from multiple coexisting mechanisms, including SA, TPA, free-carrier absorption, and thermally assisted ESA processes [28,29]. While pulsed laser systems are commonly used to characterize (NLO) properties, investigations under CW excitation remain comparatively underexplored. Given the extensive use of CW lasers with power levels ranging from milliwatts to kilowatts, particularly in visible wavelengths where the human eye exhibits peak sensitivity, the development of efficient optical limiters under sustained energy deposition is critical for eye and sensor protection. Exposure to CW laser radiation typically induces local heating within the material, causing each nanoparticle to act as an individual thermal center [30]. This results in thermo-optic effects that contribute to third-order NLO processes, including power-limiting behavior [31]. The interplay among these mechanisms is strongly governed by defect states, carrier lifetimes, and band-gap modulation [15,32]. Therefore, understanding how rare-earth doping and interfacial defect engineering influence the electronic structure is essential for designing materials with enhanced NLO performance.

In this work, we investigate the NLO response of $Nd^{3+}$-doped ZnO–GO nanostructures using the open-aperture Z-scan technique under CW excitation with wavelength $\lambda = 650\ nm$. The observed NLO response is predominantly governed by RSA, with additional contributions from saturable absorption (SA) and TPA. To elucidate the origin of the enhanced NLO response, DFT calculations are performed to examine defect formation and electronic band-structure modulation induced by $Nd^{3+}$ doping and ZnO–GO interaction. The results reveal defect-induced mid-gap states and band-gap narrowing, which facilitate ESA and contribute to the observed RSA enhancement. This combined experimental and theoretical investigation provides mechanistic insight into defect-activated NLO processes and highlights the potential of $Nd^{3+}$-doped ZnO–GO heterostructures for optical limiting and advanced photonic device applications.

## 2. Methods and Experiments

### 2.1 Materials and Reagents.

Graphite powder, Potassium permanganate ($KMnO_4$), Sulphuric Acid ($H_2SO_4$) (98%), Phosphoric Acid ($H_3PO_4$) (75%), Hydrogen Peroxide ($H_2O_2$) (35%), Sodium Hydroxide (NaOH), Zinc Nitrate ($Zn(NO_3)_2$), Neodymium Oxide ($Nd_2O_3$), Nitric Acid ($HNO_3$), Ethanol.

*Corresponding Author: kamal@du.ac.bd; pulak2021@du.ac.bd

## 2.2 Synthesis of Graphene Oxide (GO) Nanosheet.

Graphene oxide was prepared by Tour’s method. A 9:1 mixture of concentrated $H_2SO_4$ and $H_3PO_4$ (240: 28 mL) was added to a mixture of graphite powder (2.0 g, 1 wt equiv) and $KMnO_4$ (6.0 g, 3 wt equiv). The reaction mixture was then heated to 50°C and stirred for 5 h. Afterward, the reaction mixture was cooled to room temperature, and DI water ice (400 mL) and 35 % $H_2O_2$ (2 mL) were slowly added. The solution was centrifuged (at 8000 rpm for 10 min at 4°C), and the supernatant was decanted. The remaining solid material was washed copiously with DI water, 30 % HCl, and ethanol. After that, the sample was oven-dried at 50°C for 1d. The dried sample was turned into powder using a mortar and pestle and was ready for future use [33].

## 2.3 Synthesis of Zinc Oxide Nanoparticles.

ZnO was synthesized using an ultrasound-assisted chemical precipitation method. Initially, 10 g of $Zn(NO_3)_2$.nH2O was dissolved in 100 mL of deionized (DI) water under 800 rpm magnetic stirring for 30 minutes. The solution pH was subsequently adjusted to 10 by the dropwise addition of 3 M NaOH. The resulting suspension was subjected to ultrasonic treatment in a bath sonicator for 5 h. The precipitate was recovered by filtration, washed repeatedly with DI water and ethanol, and dried at 50 °C before further characterization [34,35].

## 2.4 Synthesis of ZnO-rGO Nano-structures.

For preparation of ZnO-GO, 10g $Zn(NO_3)_2.6H_2O$ was dissolved in 50 mL DI water with rigorous magnetic stirring. After that, 0.05g (0.5% of ZnO) GO dispersion in 50 mL DI water was added to the solution. Subsequently, pH was adjusted to 10 by adding 3 M NaOH solution dropwise. The solution was then sonicated in an ultrasonic bath for 5 h. The resulting precipitate was later filtered, washed with DI water and ethanol several times, dried at 50°C, and collected for further characterization [35]. During ultrasound-assisted chemical coprecipitation, GO is partially deoxygenated by two simultaneous processes. First, the alkaline medium used to precipitate ZnO promotes the removal of oxygen-containing groups [36]. Second, acoustic cavitation generates H• and •OH radicals that attack the epoxy and hydroxyl functionalities on the basal plane [37,38]. Consistent with previous one-step sonochemical syntheses [39], the resulting composite is therefore denoted ZnO–rGO.

## 2.5 Synthesis of Nd-Doped ZnO Nanostructures.

For preparation of Nd-ZnO, 10g $Zn(NO_3)_2$.nH2O was dissolved in 100 mL DI water with vigorous magnetic stirring. A separate solution of 3ml $HNO_3$ and 0.0226g $Nd_2O_3$ was then added to the solution. Subsequently, pH was adjusted to 10 by adding 3 M NaOH solution dropwise. The solution was then sonicated in an ultrasonic bath for 5 h. The resulting precipitate was later filtered, washed with DI water and ethanol several times, dried at 50°C, and collected for further characterization [35].

## 2.6 Synthesis of Nd-Doped ZnO–rGO Nanostructures.

Nd-doped ZnO–rGO nanocomposite schematically shown in Figure 1 was synthesized by an ultrasound-assisted chemical precipitation method. First, various concentrations of (0.2, 0.4, 0.8, and 1 % of ZnO) $Nd(NO_3)_3.6H_2O$ were prepared by adding dilute $HNO_3$ (2 M) dropwise to $Nd_2O_3$ under stirring. Then 10g $Zn(NO_3)_2.6H_2O$ was dissolved in 100 mL DI water with rigorous magnetic stirring. After that, the previously prepared $Nd(NO_3)_3.6H_2O$ solution was added to it. 0.05g (0.5% of ZnO) GO dispersion was also added to the solution. Subsequently, pH was adjusted to 10 by adding 3 M NaOH solution dropwise. The solution was then sonicated in an ultrasonic bath for 5 h and formed a white precipitate. The white precipitate was later filtered, washed with DI water and ethanol several times, dried at 50°C, and collected for further characterization. ZnO, Nd–ZnO, and ZnO–GO were synthesized similarly without the addition of hydrated neodymium nitrate, GO, or both GO and hydrated neodymium nitrate [35]. Due to the alkaline medium and acoustic cavitation explained in Section 2.4, the composites can be called as Nd doped ZnO-rGO nanocomposites [37–39].

*Corresponding Author: kamal@du.ac.bd; pulak2021@du.ac.bd

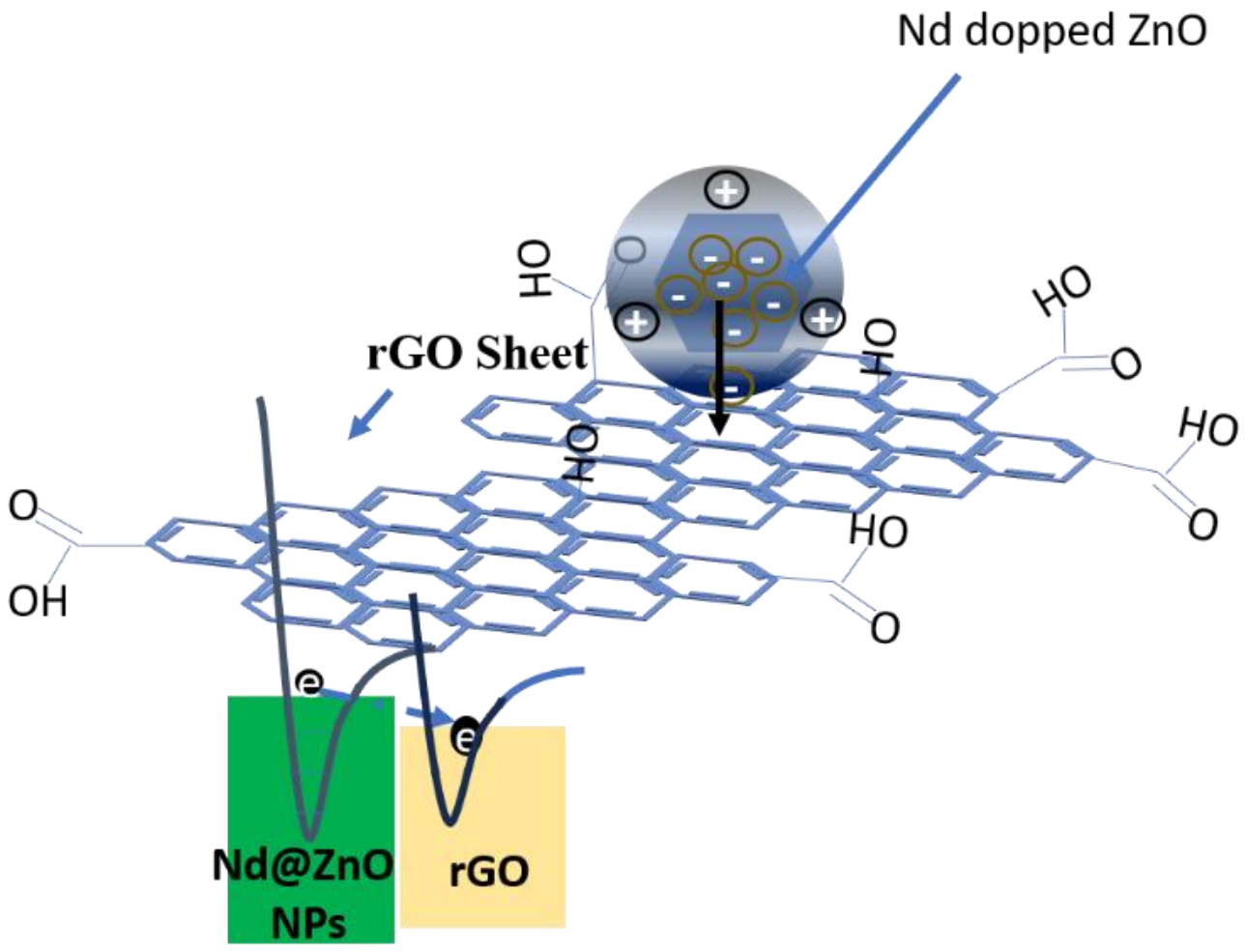

**Figure 1: An illustration of Nd doped ZnO and GO nanocomposites and the charge transfer mechanism in them**

## 2.6 Z-scan Measurements.

All synthesized samples, including pure ZnO nanoparticles, Nd-doped ZnO system, ZnO–GO nanostructure, and Nd-doped ZnO–GO nanostructures, were dispersed in deionized water and transferred into a 1 mm path-length quartz cuvette for Z-scan measurements. The linear transmittance of each dispersed solution was adjusted to approximately 70% at 650 nm in order to minimize contributions from nonlinear scattering effects. The intensity-dependent NLO absorption properties of the prepared dispersed samples were investigated using an open-aperture (OA) Z-scan technique with a continuous-wave (CW) diode laser operating at a wavelength of 650 nm. A schematic representation of the OA Z-scan experimental setup is shown in Figure 2. The laser beam was focused along the propagation axis (z-axis) using a biconvex lens with a focal length of 100 mm, producing a beam waist ($2w_0$) of 46.1 μm at the focal point (z = 0). The Rayleigh length ($z_0$), calculated using the relation $(z_0 = \pi w_0^2/\lambda)$ , was determined to be 2.57 mm, which is greater than the thickness of the quartz cuvette (1 mm), thereby satisfying the thin-sample approximation condition required for standard Z-scan formalism. The sample cuvette was mounted on a computer-controlled x–y–z translation stage and translated along the z-axis through the focal region of the beam. During the measurement, the sample was moved incrementally from the pre-focus region (lens side) to the post-focus region (detector side), passing through the focal point (z = 0). The transmitted intensity at each position was recorded using a photodetector interfaced with a data acquisition system [40]. All measurements were performed at room temperature under identical experimental conditions to ensure reproducibility and reliability of the results. Using the obtained open-aperture (OA) pattern and the optical limiting (OL) curve, the nonlinear absorption (NLA) coefficient and limiting threshold were calculated.

*Corresponding Author: kamal@du.ac.bd; pulak2021@du.ac.bd

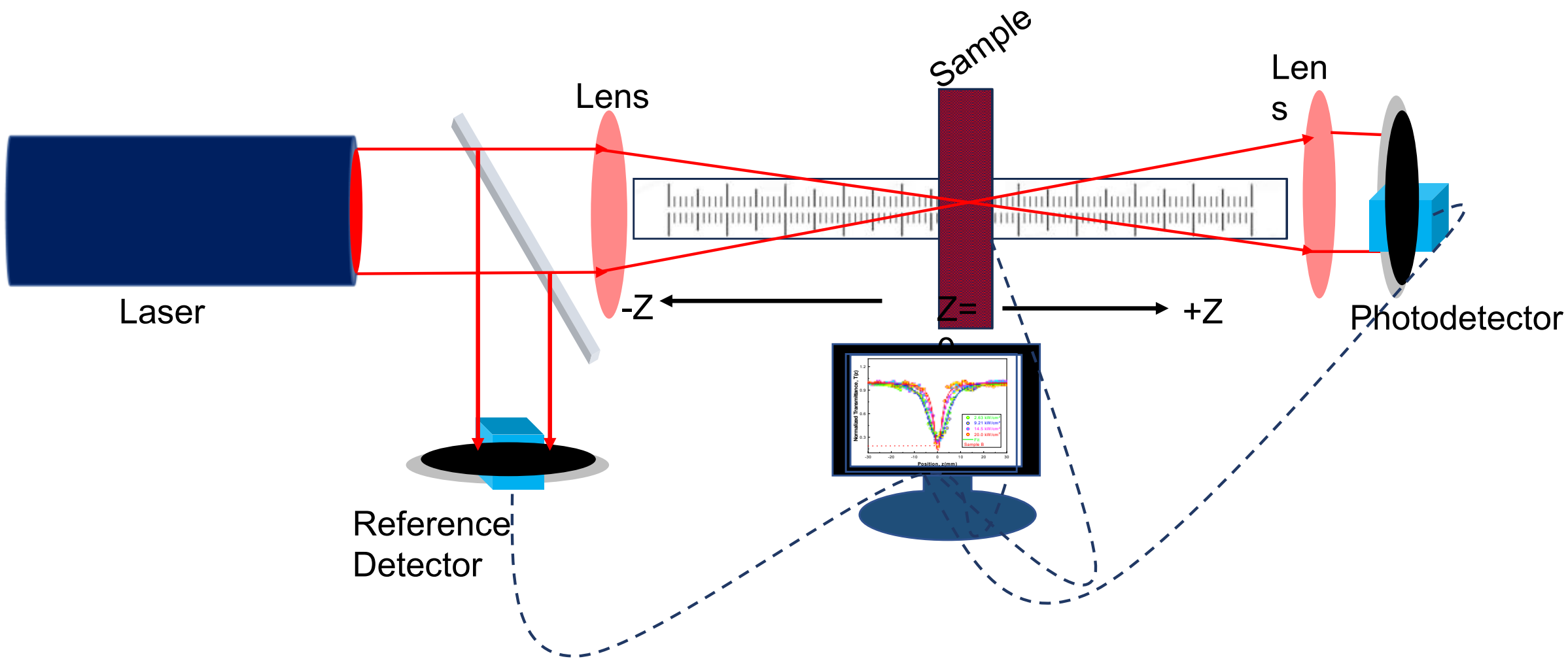

**Figure 2: The Z-scan Setup**

## 2.7 Instruments and Characterization Techniques.

The linear optical absorption properties (U-V spectra) of all prepared dispersions were examined using a Shimadzu UV-1800 UV–visible spectrophotometer. Measurements were performed in a 4 mL quartz cuvette with a 1 cm optical path length over the wavelength range of 190–1100 nm. The morphology and particle size of the synthesized nanostructures were investigated by field-emission scanning electron microscopy (FESEM) using a ZEISS Sigma 300 microscope operated at an accelerating voltage of 15 kV, with a nominal spatial resolution of ~10 nm. A transmission electron microscope (TEM) (TalosTM F200X G2 TEM 200 KV, Thermo Fisher Scientific, USA) with a resolution of 0.1 nm was used to study the morphology of the fabricated samples. Moreover, ImageJ software was used to present the size distribution of nanostructures with a normal distribution curve from the TEM image. Phase purity and crystalline structure were analyzed by powder X-ray diffraction (XRD) employing a Rigaku Ultima IV diffractometer with Cu Kα radiation ($\lambda = 1.5406$ Å). Fourier transform infrared (FTIR) spectra were recorded using an FTIR 8400S spectrometer in the wavenumber range of 400–4000 cm-1 to identify the characteristic functional groups and bonding configurations. Raman measurements were carried out using a Horiba Macro-RAM high-resolution Raman spectrometer equipped with a 785 nm diode laser excitation source. The system incorporates a flat-field output spectrograph with a single aberration-corrected concave grating (focal length: 120 mm) and a probe head with a working distance of ~4 cm, optimized for enhanced signal collection and equipped with high-performance Raman edge filters. All Raman spectra were acquired at a constant laser power of ~5 mW at the sample surface to avoid local heating effects. The acquisition time was fixed at 5 s with an identical number of accumulations for all samples to ensure consistency and comparability of spectral data. Nonlinear absorption and optical limiting threshold experiments were carried out utilizing the Z-scan method using a continuous-wave (CW) diode laser operating at 650 nm as the excitation source.

## 2.8 Computational details.

First-principles calculations were performed using the Vienna Ab initio Simulation Package (VASP) within the framework of DFT [41]. The electron–ion interactions were described using the projector augmented wave (PAW) method [42] while the exchange–correlation effects were treated within the generalized gradient approximation (GGA) using the Perdew–Burke–Ernzerhof (PBE) functional [43,44]. A plane-wave basis set with a kinetic energy cutoff of 530 eV was employed to ensure the convergence of total energies. All structures were fully relaxed using the conjugate gradient algorithm until the residual forces on each atom were less than 0.01 eV $Å^{-1}$ and the total energy convergence criterion reached $10^{-8}$ eV. Brillouin-zone integrations were carried out using a $14 \times 8 \times 1$ k-point mesh generated according to the Monkhorst–Pack scheme. To account for long-range dispersion interactions, particularly the weak van der Waals forces between the layers of the heterostructure, Grimme’s DFT-D2 correction was incorporated in all calculations [45].

*Corresponding Author: kamal@du.ac.bd; pulak2021@du.ac.bd

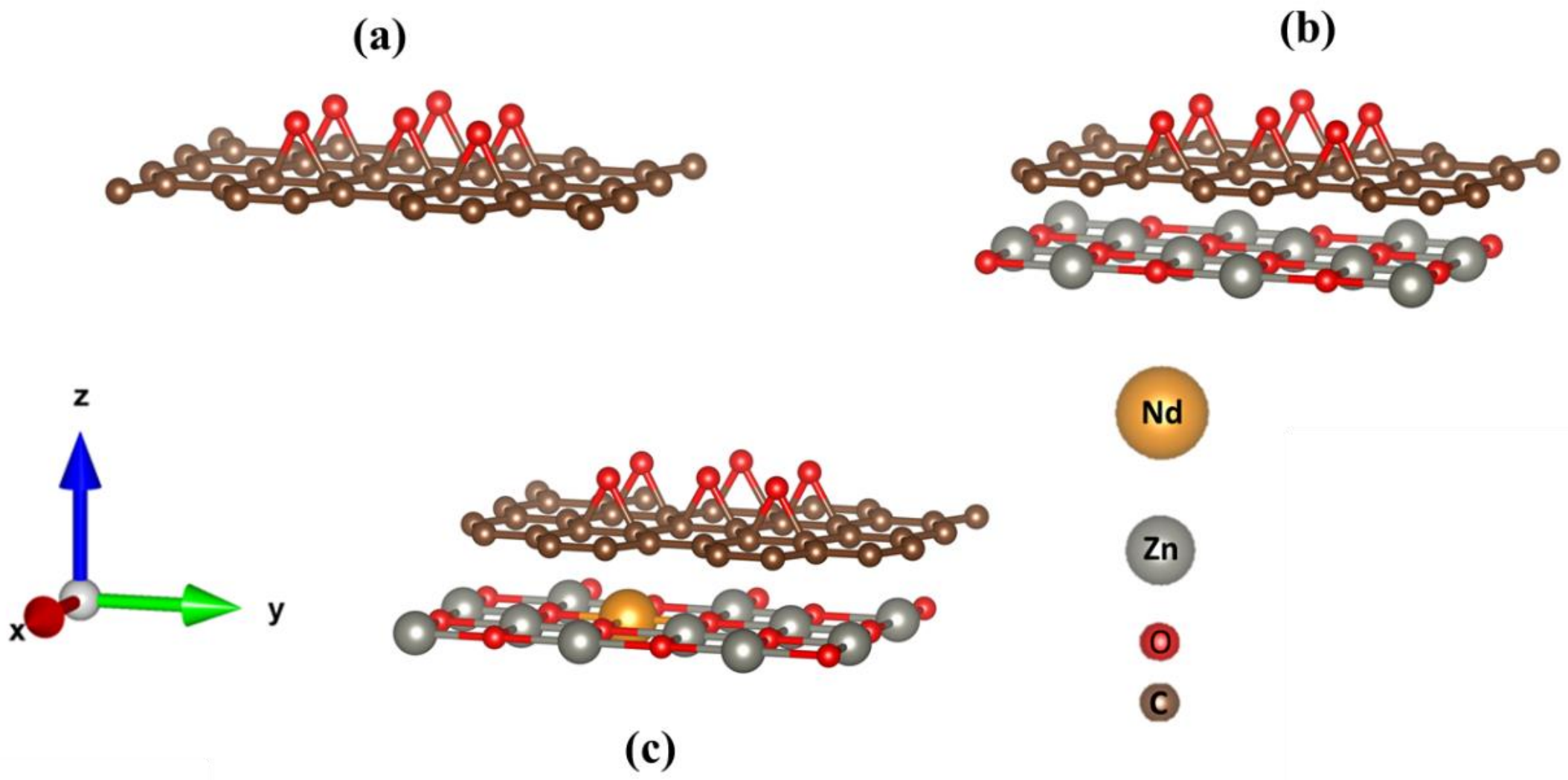

**Figure 3: (a) rGO, (b) ZnO-rGO and (c) Nd dopped ZnO-rGO**

# 3. Results and Discussion

## 3.1 Structural properties

Powder X-ray diffraction (PXRD) was used to analyze the crystalline nature and phase purity of the synthesized materials. Figure 4a presents the PXRD patterns of the samples. All samples show strong agreement with the reflection planes of the hexagonal wurtzite ZnO crystal structure (JCPDS Card no. 36-1451) with no secondary phase peaks, which indicates successful formation of Nd doped ZnO-GO nanocomposites [46]. The Nd-ZnO-GO composite samples exhibit a peak at 44.5°, which is due to the (101) plane of graphitic carbon [47,48]. It can be seen from Figure 4b and Table 1 that the major peaks have shifted to lower diffraction angles. The peaks have also broadened, which might be caused by the substitution of $Nd^{3+}$ ions with $Zn^{2+}$ in the ZnO lattice [49] and the reduction of agglomeration, as $Zn^{2+}$ ions are dispersed and anchored on the surface of GO nanosheets [50]. $Nd^{3+}$ (1.00 Å) has a larger ionic radius compared to $Zn^{2+}$ (0.74 Å). Although $Nd^{3+}$ substitution at $Zn^{2+}$ sites is possible, the large ionic-radius mismatch and charge imbalance may limit the solubility of $Nd^{3+}$ in the ZnO lattice. At higher Nd concentrations, some $Nd^{3+}$ ions may instead accumulate at grain boundaries or form secondary phases. Moreover, the increased microstrain in sample B indicates enhanced lattice distortion, potentially arising from lattice disorder and point defects. One possible reason for this enhanced distortion might be oxygen vacancies.

**Table 1: XRD measured parameters.**

| **Sample Names** | **Sample A** | **Sample B** | **Sample C** | **Sample D** |
| --- | --- | --- | --- | --- |
| **Lattice, a (Å)** | 3.2527 | 3.2528 | 3.2535 | 3.2547 |

*Corresponding Author: kamal@du.ac.bd; pulak2021@du.ac.bd

| | | | | |
|---|---|---|---|---|
| **Lattice, c (Å)** | 5.2241 | 5.2242 | 5.216 | 5.2045 |
| **Crystallite Size, t (nm)** | 17 | 16 | 25 | 27 |
| **Microstrain, ε × 10^-3** | 6.68 | 8.06 | 2.64 | 2.33 |

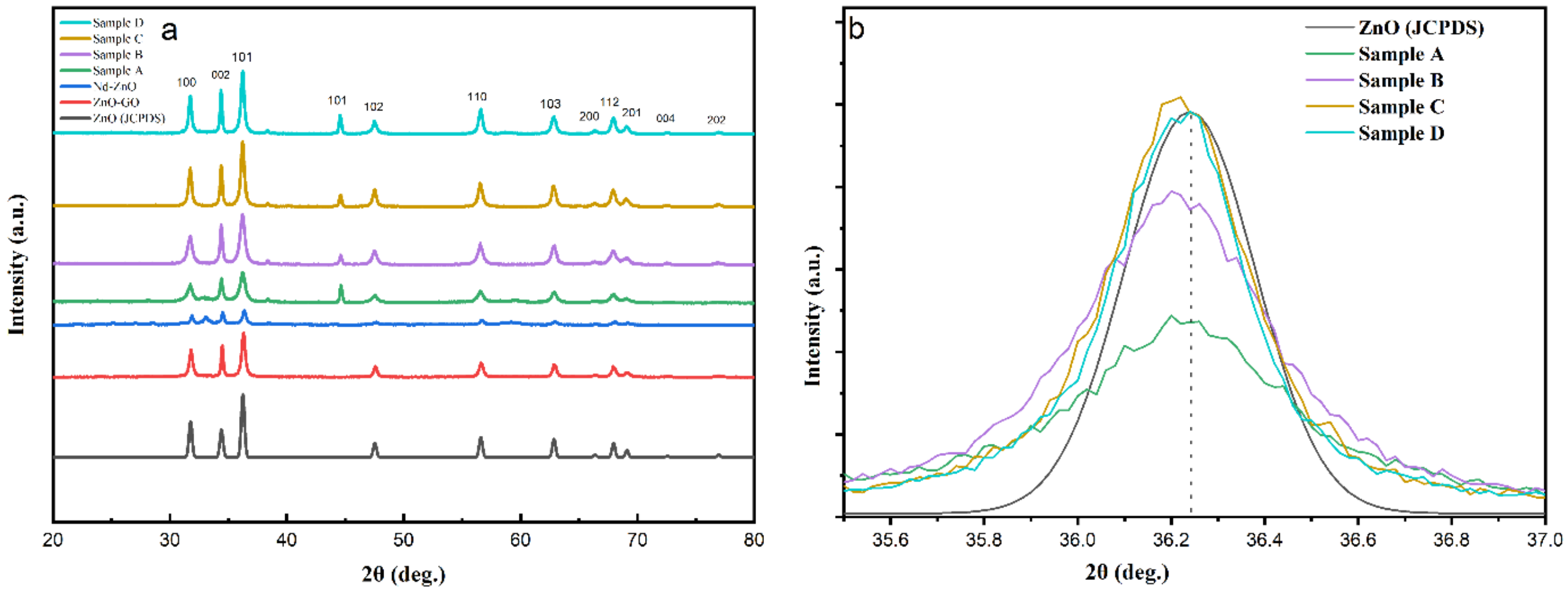

**Figure 4: XRD peak analysis of the synthesized samples.**

## 3.2 Morphology and microstructure

*Corresponding Author: kamal@du.ac.bd; pulak2021@du.ac.bd

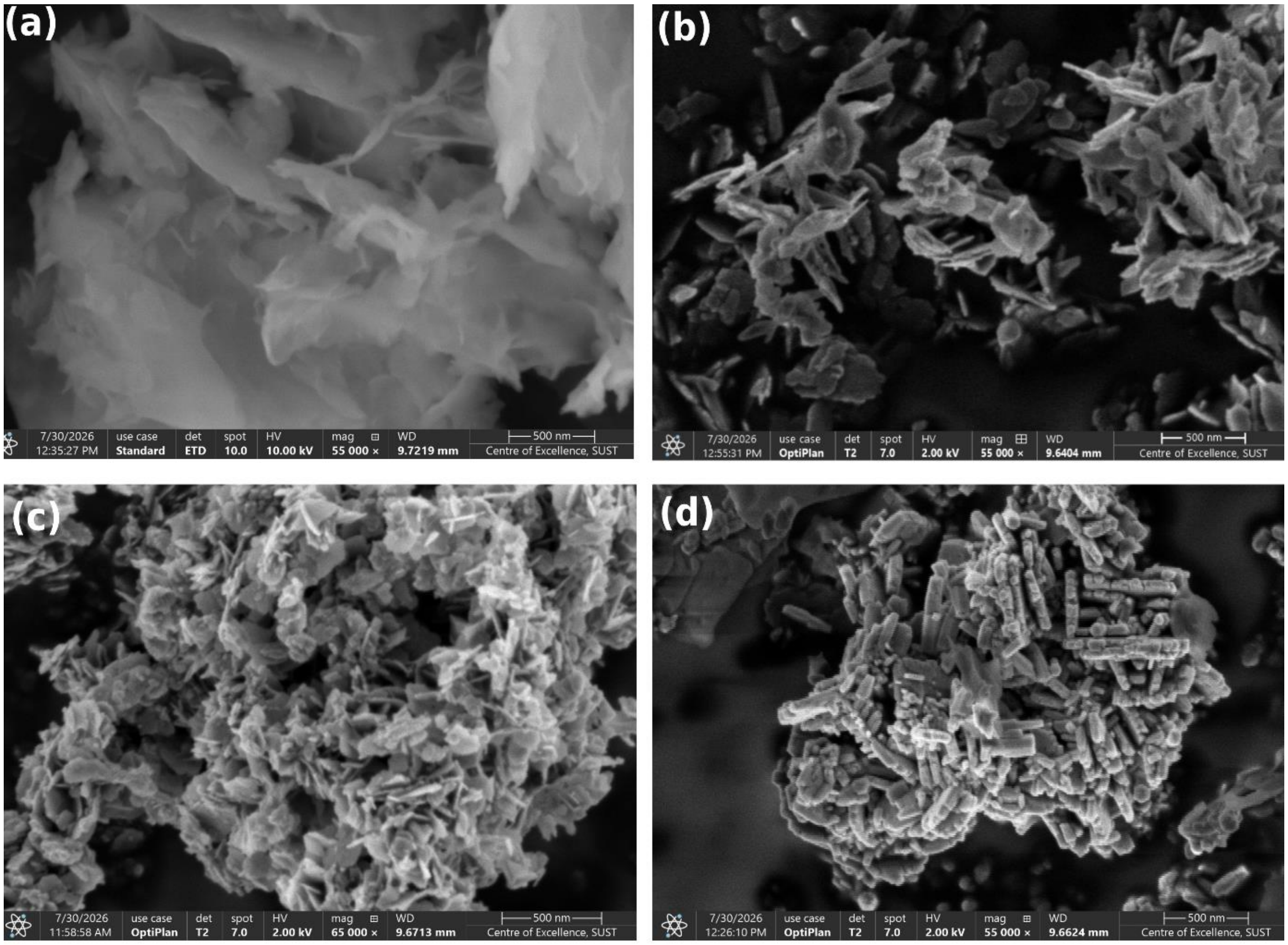

**Figure 5: FE-SEM Image of (a) ZnO, (b) Nd doped ZnO, (c) Sample B, (d) Sample D.**

*Corresponding Author: kamal@du.ac.bd; pulak2021@du.ac.bd

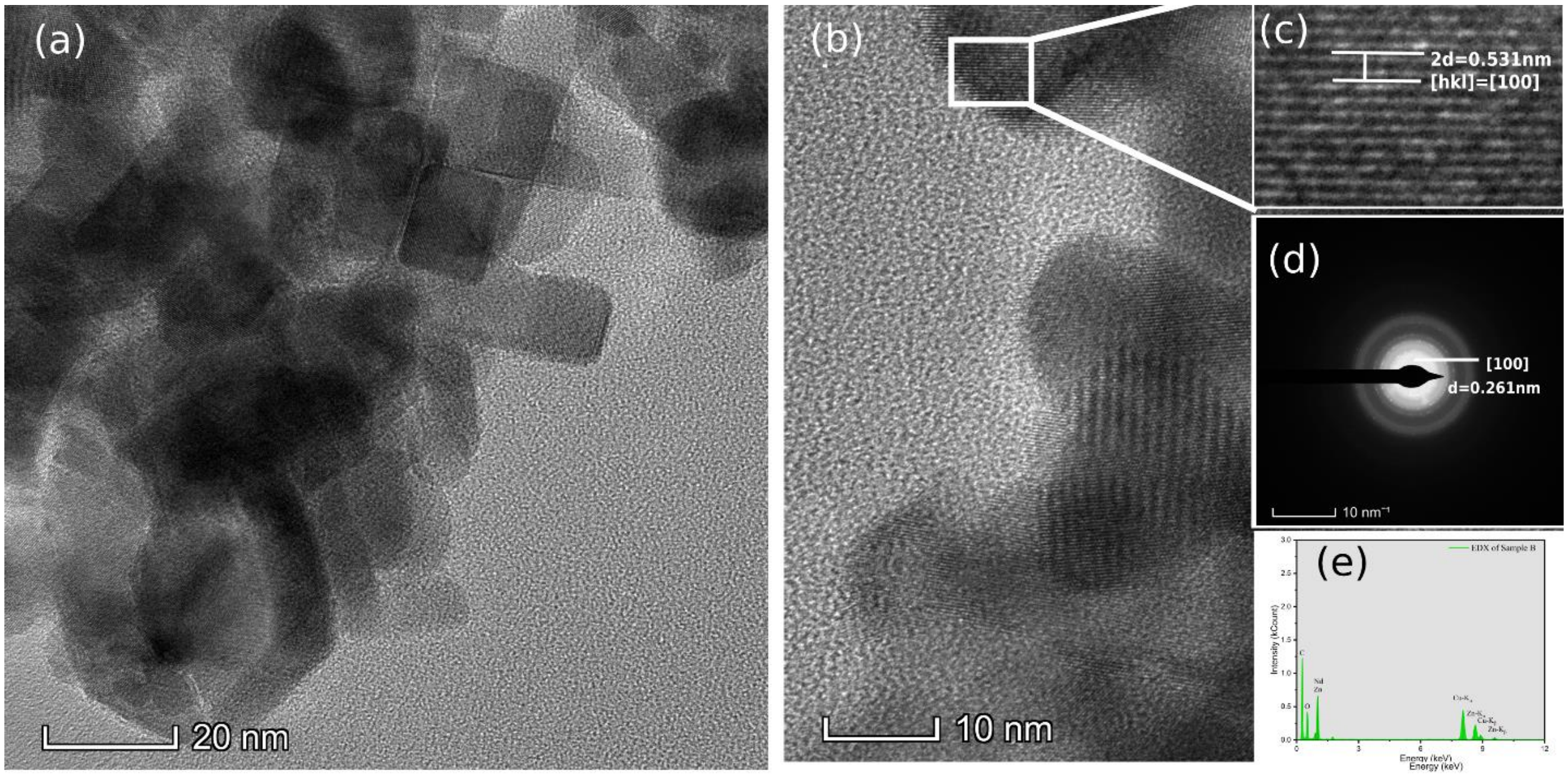

**Figure 6: TEM image of (a) Sample B NPs, (b) Amplified Image, (c) Zoomed-in plane [100], (d) SAED Image, (e) Elemental analysis from EDX.**

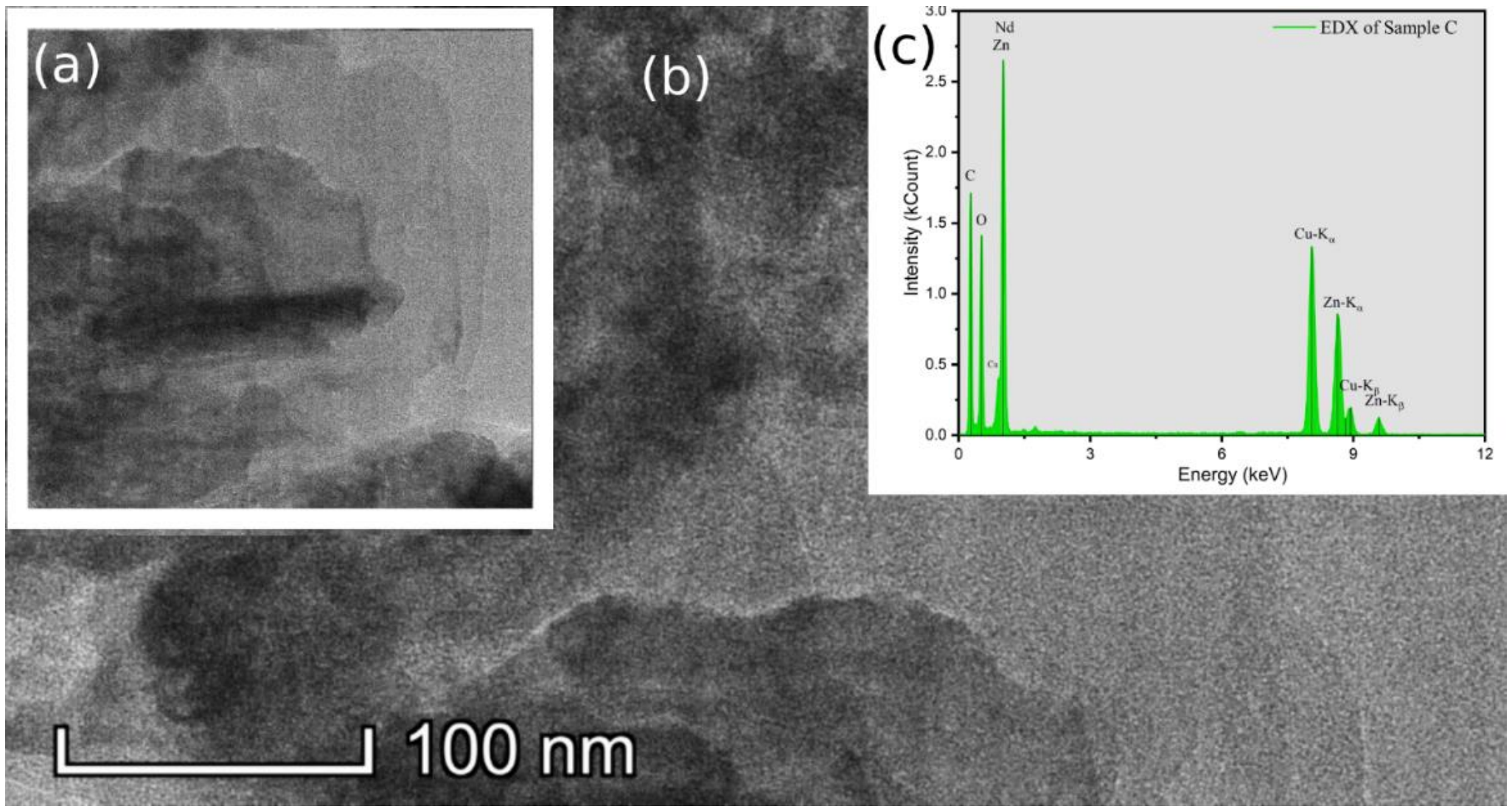

**Figure 7: Sample C (a) Enlarged view of GO sheets, (b) GO sheets with particles on the top of the sheet, (c) EDX**

Surface morphology of the samples was studied using field emission scanning electron microscopy (FE-SEM). Figure 5(a-d) displays a clear view of the synthesized nanocomposites (NCs) and shows that the petal shape of ZnO (Figure 5a) was broken by the incorporation of Nd and the composition with GO, which can be seen in the FE-SEM images shown in Figure 5(b-d). During nucleation formation, the dopant and precipitating agent NaOH affect the degree of supersaturation at ZnO nuclei, and they can also change the morphology of the synthesized samples [51]. The Samples have also been observed under transmission electron microscopy, as shown in Figure 6(a-e). The mean particle size of Nd dopped ZnO was estimated at around 28 nm using ImageJ software. The sizes slightly decreased in sample B and increased slightly in the other two samples, which is compatible with the XRD crystallite sizes. Figure 6(c) clearly shows the (100) plane distance, identical to the XRD result, and Figure 6(d) identifies all the prominent planes in the reciprocal space. Another striking finding observed in Figure 7(a-c) is that the particles are stacked between the GO layers, which is important for the composite's optical and electronic properties. The elemental analysis from Figure 6(e) and Figure 7(c) shows that the peaks of Zn-Lα and Nd-Mα at around 1.01 keV and 0.98 keV were merged, and the peak intensities increased in sample C, indicating a larger Nd doping ratio there.

*Corresponding Author: kamal@du.ac.bd; pulak2021@du.ac.bd

### 3.3 Surface chemistry and electronic states

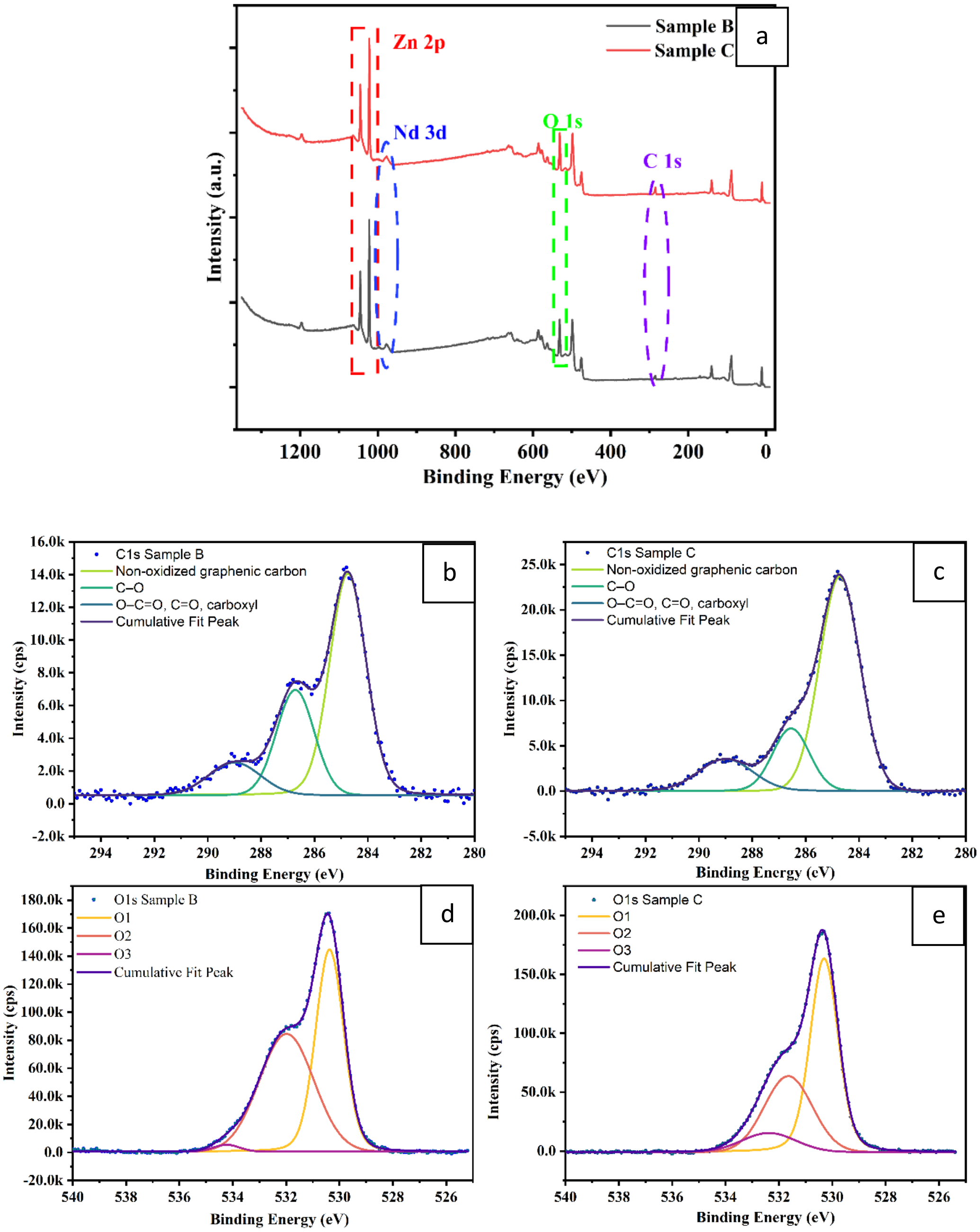

*Corresponding Author: kamal@du.ac.bd; pulak2021@du.ac.bd

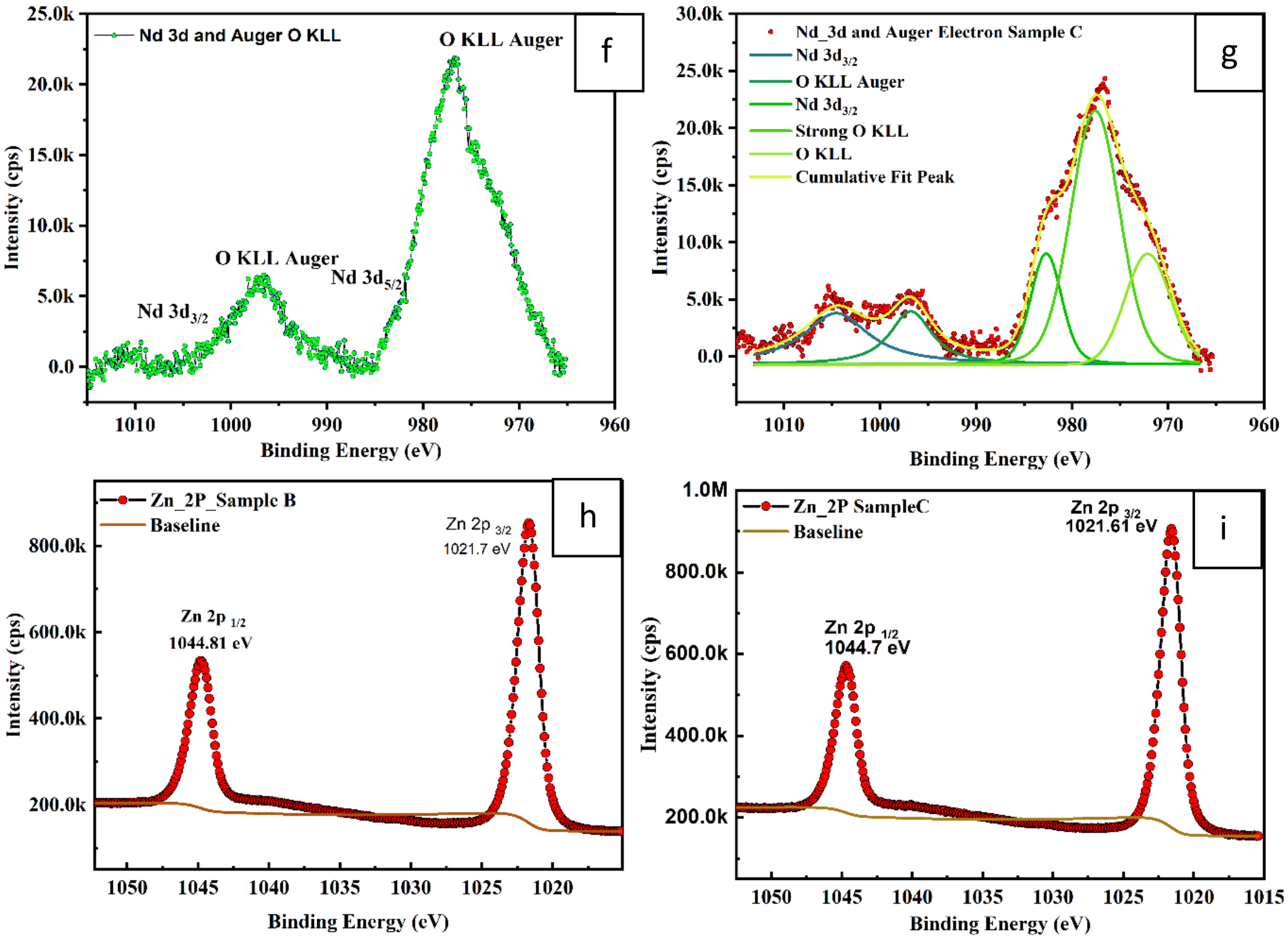

**Figure 8: (a) Full-scale (1300-0 eV) XPS survey of Samples B and C, (b-c) Deconvoluted C 1s peaks of Samples B and C, (d-e) Deconvoluted O 1s peaks of Samples B and C, (f-g) Nd 3d peaks merged with O KLL Auger of Samples B and C, (h-i) Zn 2P peaks of Samples B and C.**

Figure 8a indicates the elemental analysis of samples B and C using X-ray photoelectron spectroscopy (XPS) and provides evidence of the presence of elements from the peaks at particular binding energies of electronic bands. The deconvoluted C 1s peaks shown in Figure 8b and c for samples B and C, showing three peaks at 284.74 eV for non-oxidized graphenic carbon, 286.71 eV for carbons with C-O hydroxyl groups, and 288.99 eV for carbons with O-C=O carboxyl groups; potentially ester groups in sample B, shifted to 284.71 eV, 286.54 eV, and 288.99 eV, indicating broadly similar carbon bonding environments in the samples [52–54]. The O 1s peaks of samples B and C shown in Figure 8 d and e display a slightly lower binding energy in sample C than in B. The first peak at 530.57 eV indicates the ZnO oxygens, and the peak at 531.64 eV is for the surface-adsorbed hydroxyl and strongly bound $H_2O$, and the third peak around 532-535 eV is for functional groups of GO [55,56]. In Figure 8 f and g, the peaks for the two components of the spin-orbit doublet of the Nd 3d electronic state at around 982.7 eV ($3d_{5/2}$) and 1004.6 eV ($3d_{3/2}$) were weak and partially obscured by overlapping O KLL Auger features, making them difficult to identify for sample B, as the Nd content is relatively low in sample B, although the peaks were clearly identified along with Auger electron peaks in sample C, as Nd was relatively abundant in sample C. To gain further insight, the area under the peaks for Zn 2p orbitals decreased by 7.8% for sample C, as shown in Figure 8h-i [57,58].

## 3.4 Vibrational properties

*Corresponding Author: kamal@du.ac.bd; pulak2021@du.ac.bd

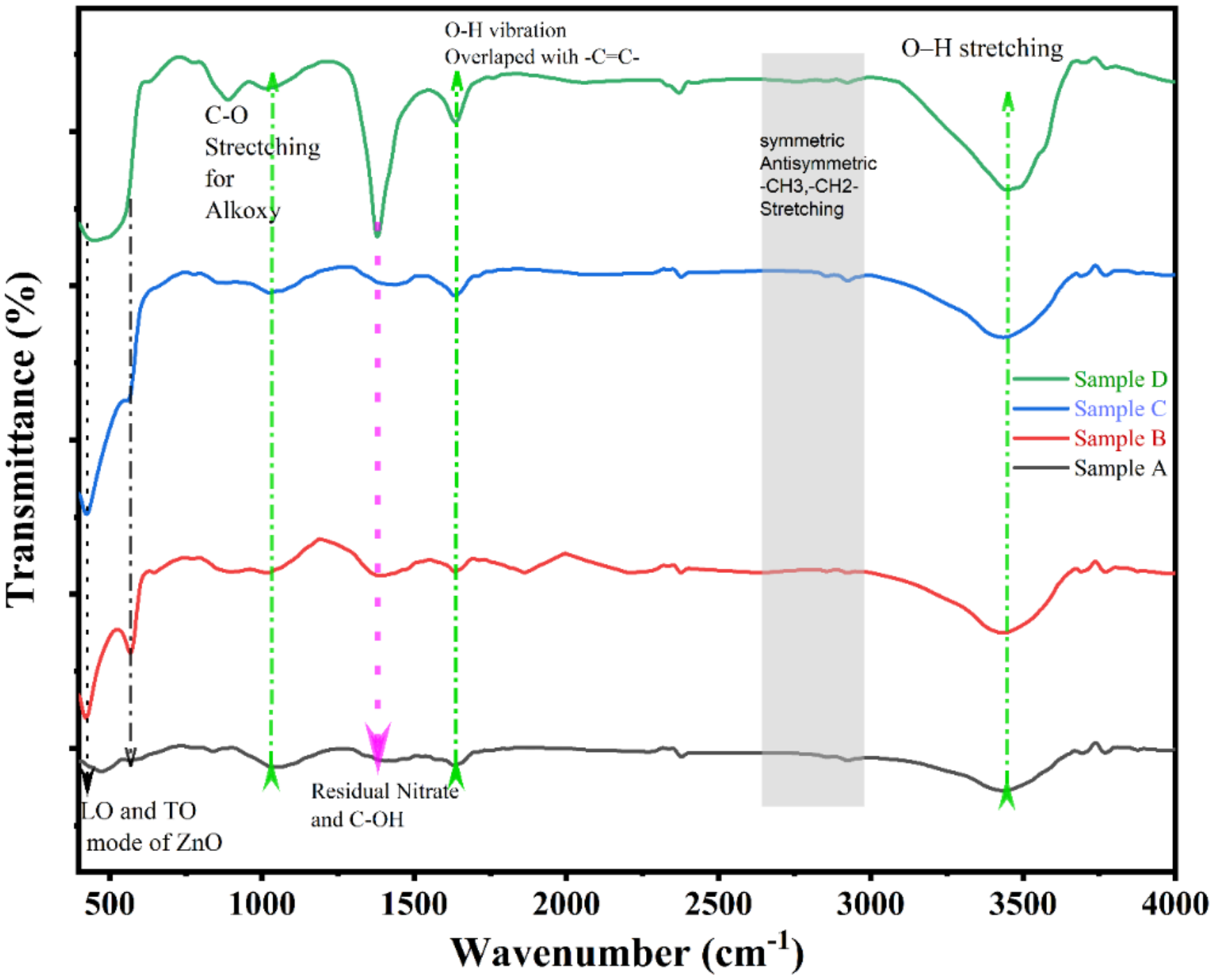

**Figure 9: FTIR spectroscopy of the as-synthesized samples**

Figure 9 shows the FTIR spectra of the as-synthesized samples A-D, revealing their vibrational characteristics. Two separated phonon modes for Zn-O bonding, named longitudinal-optical (LO) at 574 cm-1 and transverse-optical (TO) at 421 $cm^{-1}$ relative to the phonon’s propagation direction, are seen in these spectra [59]. As doping content increases, these peaks broaden and merge due to structural disorder and overlapping vibrations. They also weaken, making one component difficult to resolve in sample D. The presence of GO in the composite can be assigned to the peak at 1033 cm-1 (C-O stretching of the alkoxy group) and peaks from 2600 cm-1 to 3000 cm-1 (symmetric and antisymmetric CH3- and -CH2- stretching). The peaks at 1377 $cm^{-1}$ and 1632 $cm^{-1}$ can be assigned to overlapping residual nitrate and C-OH, and overlapping -C=C- and surface-adsorbed O-H bending. The broad peak near 3500 $cm^{-1}$ is due to O-H stretching [60].

*Corresponding Author: kamal@du.ac.bd; pulak2021@du.ac.bd

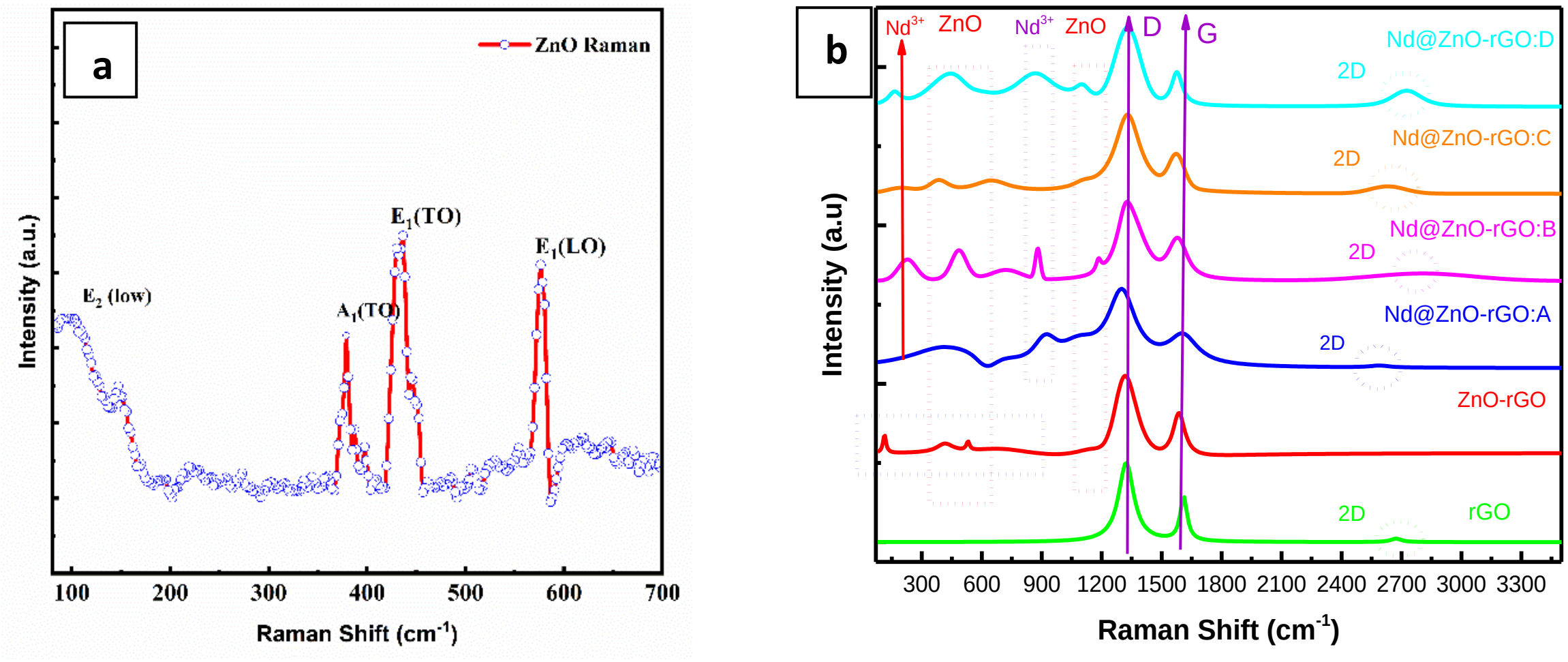

**Figure 10: (a) enlarged Raman shift of ZnO, (b) Raman shift of all samples.**

We systematically analyzed the Raman spectra of rGO, ZnO–rGO, and Nd-doped ZnO–rGO nanocomposites shown in Figure 10 to investigate structural evolution, defect density, and interfacial interactions. The Raman spectrum of ZnO is consistent with the hexagonal wurtzite structure (space group $P6_3mc$, $C_{6v}$), where the zone-center optical phonons follow the irreducible representations: $\Gamma = A_1 + E_1 + 2E_2 + 2B_1$; $A_1$ and $E_1$ modes are polar (splitting into TO and LO components), $E_2$ modes are nonpolar and Raman active, and $B_1$ modes are silent. The peak at 99 $cm^{-1}$ is assigned to the $E_2$(low) mode, associated with Zn sublattice vibrations, while the intense peak at 434 $cm^{-1}$ corresponds to the $E_2$(high) mode arising from oxygen vibrations, confirming the phase-pure wurtzite structure and good crystallinity. The mode at 379 $cm^{-1}$ is attributed to $A_1$(TO), related to polar vibrations along the c-axis. The band at 576 $cm^{-1}$ is assigned to the $E_1$(LO) mode, whose enhanced intensity is linked to defect-induced relaxation of Raman selection rules and strong Fröhlich coupling, indicating the presence of intrinsic defects such as oxygen vacancies and zinc interstitials. The high-frequency feature at 1063 $cm^{-1}$ is attributed to a second-order (2LO) Raman process, originating from multi-phonon scattering and enhanced electron–phonon interaction. Overall, the coexistence of strong $E_2$(high) and LO-related modes indicates high crystalline quality with a finite concentration of intrinsic defects, consistent with previous reports [61,62]. The rGO sample exhibits two significant bands at 1330 $cm^{-1}$ (D band) and 1617 $cm^{-1}$ (G band), along with a weak 2D band at 2671 $cm^{-1}$. The D band arises from breathing modes of $sp^2$ carbon rings activated by defects, while the G band corresponds to the in-plane vibration of $sp^2$-bonded carbon atoms. Moreover, the moderate intensity ratio ($I_D/I_G$) indicates the level of disorder, characteristic of reduced graphene oxide with residual defects and oxygen functionalities [63]. The weak 2D band suggests a multilayered and partially disordered graphene structure rather than pristine graphene [64]. In ZnO–rGO hybrids, the observed spectrum can be interpreted as a superposition of the D and G modes associated with rGO and the $A_1$(TO), $E_2$(low), $E_2$(high), and $E_1$(LO) vibrational modes associated with ZnO. However, the $A_1$(TO) and the $E_1$(LO) modes of this hybrid are blue-shifted to 383 and 437 $cm^{-1}$, and the $E_2$(high) mode is blue-shifted to 570 $cm^{-1}$, compared to pristine ZnO. In this hybrid material, the D and G band of rGO experiences a slight blue shift accompanied by an increase in the defect ratio, indicating interlayer coupling and charge transfer between ZnO and rGO, along with the generation of additional structural defects [27,61,65]. The 2D band becomes insignificant, suggesting disruption of graphene stacking due to ZnO nanoparticle anchoring. On the other hand, $Nd^{3+}$ incorporation induces systematic modifications in both ZnO phonon modes and rGO-related features. This is attributed to the replacement of the larger $Nd^{3+}$ ion by the smaller $Zn^{2+}$, which leads to the expansion of both the lattice parameter and size [27].

*Corresponding Author: kamal@du.ac.bd; pulak2021@du.ac.bd

Introduction of a dopant into lattice sites can alter the local environment and affect the vibrational mode. For Nd-doped ZnO–rGO, the shifting of the ZnO-related modes appears, and additional features in the 201 and 700–990 $cm^{-1}$ range, which are attributed to defect-activated vibrational modes and local lattice distortions induced by $Nd^{3+}$ ions [8,66,67]. A weak 2D band at 2603 $cm^{-1}$ persists, confirming the retention of graphene domains. At the higher doping levels (Sample C, Sample D), the ZnO-related modes exhibit noticeable shifts at 163 and 407 $cm^{-1}$, indicating significant lattice distortion due to Nd incorporation. But in Sample B, the ZnO $E_2$(high) mode shifts slightly to 442 $cm^{-1}$ and the peak becomes broader, suggesting lattice distortion induced by $Nd^{3+}$ incorporation. These observations reveal that the local symmetry in the doped samples is slightly different from that of the undoped ZnO-rGO; the higher degree of disorder associated with the increasing amount of Nd incorporated is responsible for the broadening of the Raman peaks [67–70]. Additional significant peaks at 223, 735, and 886 $cm^{-1}$ further support strong defect formation and possible secondary vibrational modes rather other samples. The D and G bands show an increased defect ratio of 1.32, indicating progressive defect generation and enhanced interaction between ZnO and rGO with $Nd^{3+}$. Concurrent shifts in the G band and ZnO phonon modes provide evidence of strong electronic coupling and lattice distortion induced by Nd incorporation. These results demonstrate that Nd doping effectively tunes both the defect density and interfacial interactions in ZnO–rGO composites, which is expected to significantly influence their functional properties.

## 3.5 Linear optical properties

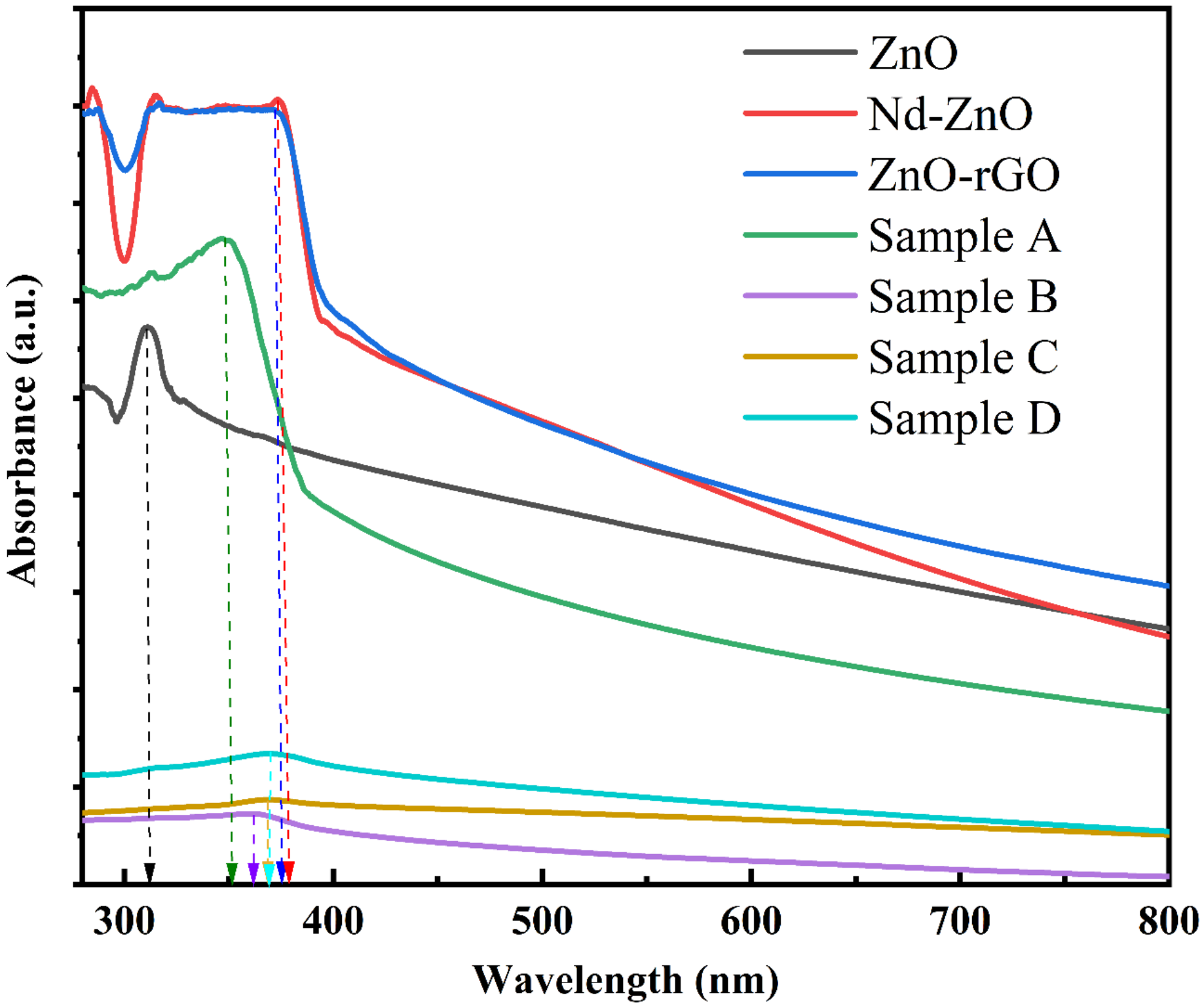

**Figure 11: UV-Vis spectra of undoped, doped, and composite samples**

The UV-Visible (UV-Vis) spectra of ZnO, Nd-ZnO, ZnO-rGO and Nd-doped ZnO–rGO nanocomposites (Sample A-D) are shown in Figure 11. The electronic band gap of the materials was determined by Tauc plots using the relation:

$$\alpha h\nu = A (h\nu - E_g)^n$$

*Corresponding Author: kamal@du.ac.bd; pulak2021@du.ac.bd

where α is the absorption coefficient ($α=2.303A/t$); A is the absorbance and t is the cuvette thickness), h is Planck’s constant; ν is the photon frequency, and $E_g$ is the optical band gap. The value of n can be 1/2, 3/2, 2, or 3, depending on the nature of the electronic transition responsible for absorption. For a direct band gap semiconductor, the value of n is 1/2. As shown in the supplementary file, a simple extrapolation of the linear portion of the $(αhν)^2$ versus photon energy (hν) curve to the x-axis yields the optical band gap value of the sample [71]. The obtained band gap value for ZnO is 3.6 eV, and those of ZnO–rGO, Nd–ZnO, and Nd-doped ZnO–rGO nanocomposites ranged from 3.08 eV to 2.57 eV, with Nd-ZnO-rGO (1 % Nd in ZnO) nanocomposite recording the smallest. Compared to ZnO, all of the samples showed red shifts in the UV-Vis absorption spectrum. This red shift is caused by the formation of a substate within the band gap of ZnO. This substate is formed by the Nd nanoparticle, which is interpreted as the sp–f exchange interaction between the band electrons and localized f electrons of the $Nd^{3+}$ ions that are substituting $Zn^{2+}$ ions. The exchange interactions between s–f and d- f orbitals give rise to a negative and positive correction to the conduction band and valence band edges, respectively, resulting in a decrease in the band gap. As a result, the band gap is narrowed, and electrons can be excited by visible light from the valence band (VB) of ZnO to the newly formed intermediate states [35,72,73]. Also, the decrease in band gap and red shift in UV-Vis spectra after introducing GO can be attributed to the increase in the surface charge and electronic coupling between ZnO nanoparticles and GO sheets. Due to the Burstein-Moss effect, usually the Fermi level in the ZnO semiconductor is closer to the conduction band, which results in an increased band gap. But, after introducing GO, the ZnO/GO nanohybrid can carry the excited electrons to the GO sheet through π electrons, clear the conduction band, and quench the Burstein-Moss effect. Thereby, the Fermi energy level is dropped and moved near the valence band, which results in the reduction of the energy band gap [71,74]. It can be concluded that the synergistic effects of $Nd^{3+}$ and GO further decreased the band gap in the Nd-ZnO-rGO composite.

## 3.6 Nonlinear optical response and optical limiting

### 3.6.1 Theoretical modeling with SA and RSA effects

The electric field distribution for a Gaussian laser beam (for a $TEM_{00}$) incident on a thin nonlinear medium can be expressed as follows [75,76]:

$$E(z,r) = E_0 \left(\frac{w_0}{w(z)}\right) e^{-\frac{r^2}{w^2(z)}} e^{-i\frac{kr^2}{2R(z)}} e^{-i\varphi(z)} \ldots\ldots\ldots\ldots\ldots\ldots\ldots \quad (1)$$

where $E_0$ represents the amplitude of the electric field associated with the incident beam.

The beam waist $w(z)$ at $z$ is related to the beam waist $w_0$ at the focus by the relation $w^2(z) = w_0^2(1 + z^2/z_0^2)$, where $z_0 = \frac{\pi w_0^2}{\lambda}$ is the Rayleigh length, λ is the wavelength of the laser beam, $k = \frac{2\pi}{\lambda}$ is the wave vector, $R(z) = z(1 + z^2/z_0^2)$ is the radius of curvature of the wavefront. The term $e^{-i\varphi(z)}$ in the electric field provides the radially uniform phase variations.

Under slowly varying envelope approximation (SVEA), and in the presence of nonlinear absorption (under the thin-film sample approximation, $L \gg z_0$), the intensity and phase change within the sample can be expressed by a pair of differential equations as [76,77]

$$\frac{dI(z)}{dz} = -\alpha(I)I(z) \quad \text{and} \quad \frac{d\Delta\varphi}{dz} = \Delta n(I)k \ldots\ldots\ldots\ldots\ldots\ldots\ldots \quad (2)$$

where $z$ denotes the propagation distance, $\alpha(I)$ includes all the linear and nonlinear absorption terms.

The attenuation of the laser beam propagating through an absorbing medium can be described by the following phenomenological expression,

*Corresponding Author: kamal@du.ac.bd; pulak2021@du.ac.bd

$$\frac{dI(z)}{dz} = -\alpha_0 I(z) - \beta I^2(z) - \gamma I^3(z) - \delta I^4(z) \ldots \ldots \ldots \ldots \tag{3}$$

Here, $I(z)$ represents the laser intensity along the propagation direction ($z$-axis) of the beam. The terms $\alpha_0$, $\beta$, $\gamma$, $\delta$ represents the linear absorption coefficient, 2PA (TPA), 3PA, and 4PA coefficients.

To characterize nonlinear absorption through OA Z-scan measurements, we use an optical nonlinearity model that incorporates SA and RSA to accurately fit the experimental data. In the NLO absorption process, the laser intensity-dependent absorption coefficient $\alpha(I)$ can be expressed by

$$\alpha(I) = \alpha_0 + \alpha_{SA}(I) + \alpha_{RSA}(I). \tag{4}$$

$\alpha_0$ is the linear absorption coefficient, $\alpha_{SA}(I)$ and $\alpha_{RSA}(I)$ represent SA, RSA, respectively.

When the sample shows RSA originating from 2PA (TPA), 3PA, 4PA, or ESA absorption processes, the coefficient $\alpha_{RSA}(I)$ can be represented as [78]

$$\alpha_{RSA}(I) = \beta I + \gamma I^2 + \delta I^3 \ldots \tag{5}$$

where, $I$ is the laser Intensity, $\beta$, $\gamma$, and $\delta$ correspond to the 2PA (TPA) coefficient, 3PA coefficient, and 4PA coefficient, respectively.

When only the SA effect is taken into account, the intensity-dependent absorption coefficient $\alpha_{SA}(I)$ can be modeled by [79]

$$\alpha_{SA}(I) = \frac{\alpha_0}{1 + I/I_s} \ldots\ldots.. \tag{7}$$

$I_s$ is the saturable intensity. The normalized transmittance in the OA Z-scan measurements can be expressed by $T = (1 - \alpha L)/(1 - \alpha_0 L)$, so the normalized transmittance for the SA effect can be given by

$$T = \left(1 - \frac{\alpha_0 I_s L}{I_s + I(z)}\right)/(1 - \alpha_0 L) \ldots\ldots.. \tag{8}$$

Here, $I(z)$ is the intensity at the sample position $z$, and its expression is $I(z) = I_0/(1 + z^2/z_0^2)$.

When considering the saturable-TPA (SA+RSA) model, which accounts for both SA and TPA effects, the intensity-dependent absorption coefficient $\alpha_{SA+RSA}(I)$ can be expressed as follows: [80,81]

$$\alpha_{SA+RSA}(I) = \frac{\alpha_0}{1 + I/I_s} + \beta I \ldots\ldots\ldots\ldots\ldots \tag{9}$$

Then the normalized transmittance equation in the *Z*-scan measurement becomes:

$$T(z) = \left(1 - \frac{\alpha_0 I_s L}{I_s + I(z)} - \beta I L\right)/(1 - \alpha_0 L) \ldots\ldots\ldots\ldots\ldots\ldots\ldots\ldots \tag{10}$$

When both SA and RSA coexist, the experimental results can be fitted using the above formulas.

$$T(z) = \left(1 - \frac{\alpha_0 I_s L}{I_s + I_0/(1 + z^2/z_0^2)} - \frac{\beta I_0 L}{1 + z^2/z_0^2}\right)/(1 - \alpha_0 L) \ldots.. \tag{11}$$

### 3.6.2 Experimental OA Z-scan curve representations

The experimental Z-scan results are fitted by equation (11), and the calculated nonlinear absorption coefficients (β), and saturable intensity ($I_s$) are summarized in Table 2. The fitting procedure was performed using the Levenberg–Marquardt nonlinear least-squares algorithm implemented in Origin software routine [82,83]. The obtained fitting parameters were subsequently used to quantify and compare the nonlinear absorption responses of the investigated nanostructures. The normalized optical transmittance of ZnO and Nd-ZnO as a function of $z$ is shown in Figure 12(a–b). ZnO samples did not exhibit any nonlinear absorption, as indicated by the flat OA Z-scan curves (see Figure 12a). In contrast, at very low input pump intensity, Nd-ZnO exhibited a very weak transmittance peak at the focal position ($z = 0$), indicating the presence of a small SA effect in the Z-scan response. On the other hand, the Z-scan curve of Nd-ZnO is characterized by a single transmission valley at $z = 0$, accompanied by two transmission humps positioned symmetrically on either side of the peak. This behavior demonstrates the coexistence of RSA, as evidenced by the transmission valley, and SA, as evidenced by the two transmission humps. The SA behavior is associated with intensity-dependent absorption bleaching. In contrast, the observed RSA behavior may originate from nonlinear absorption mechanisms such as TPA, ESA, or a combination of both. Equation (11), which incorporates both SA and RSA effects, was employed to fit these Z-scan curves. Pristine ZnO exhibits negligible nonlinear absorption under 650 nm excitation, which is consistent with its wide band gap (3.6 eV) and the absence of accessible band-to-band transitions at this photon energy. The lack of measurable nonlinear response indicates that intrinsic defect density and excited-state population under CW excitation are insufficient to activate significant ESA or multiphoton processes.

*Corresponding Author: kamal@du.ac.bd; pulak2021@du.ac.bd

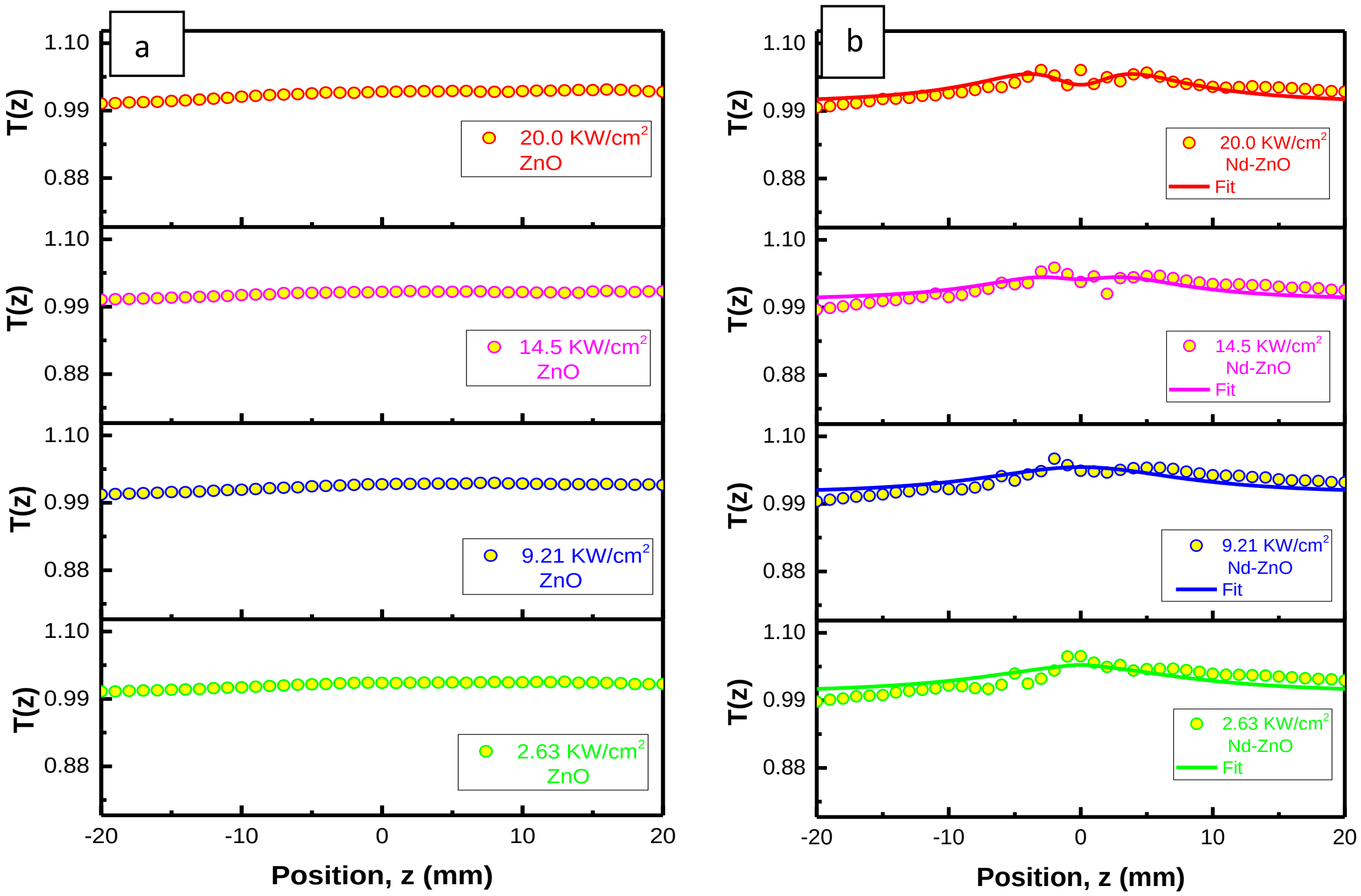

**Figure 12: Intensity-dependent OA Z-scan results of (a) ZnO and (b) Nd-ZnO with theoretical fitting**

Figure 13 (a-e) illustrates the OA Z-scan experimental curves together with their theoretical fits marked by the solid line, which reveal the nonlinear absorption behavior for five distinct batches of samples such as ZnO-rGO, Sample A, Sample B, Sample C, and Sample D at different peak input intensities. The observed symmetrical transmittance dip profile of the curvature-normalized Z-scan data in the graphs ensures the existence of nonlinear absorption. This symmetric valley Z-scan curve suggests the presence of RSA due to TPA and ESA, a process where ESA dominates over ground-state absorption.

Figure 13(a) shows the valley-shaped Z-scan curves of ZnO–rGO at four different on-axis peak intensities (2.63, 9.21, 14.5, and 20.0 kW/cm$^2$) under 650 nm excitation. The normalized transmittance profiles at all four intensities exhibit moderate nonlinear absorption, primarily due to RSA, with a minor contribution from SA. At the maximum intensity of 20.0 $kW/cm^2$, the modulation depth is estimated to be approximately $\sim 50.7\%$. The small humps observed in the Z-scan curves suggest the presence of minor SA effects, which may be attributed to ground-state bleaching [84]. As the incident intensity increases, the nonlinear absorption coefficient also increases gradually. Overall, ZnO–rGO exhibits a moderate RSA response, which may originate from strong interfacial electronic coupling between the ZnO nanoparticles and the π-conjugated rGO network, together with thermally induced ESA. Moreover, under CW illumination, photogenerated electrons in ZnO are efficiently transferred to rGO, where they become delocalized and accumulate due to the relatively long carrier lifetime in graphene-based systems. This charge-transfer process enhances ESA and free-carrier absorption, resulting in a strong RSA response. The rGO sheets also facilitate heat dissipation and stabilize photoinduced carriers, further strengthening the nonlinear absorption under continuous excitation.

*Corresponding Author: kamal@du.ac.bd; pulak2021@du.ac.bd

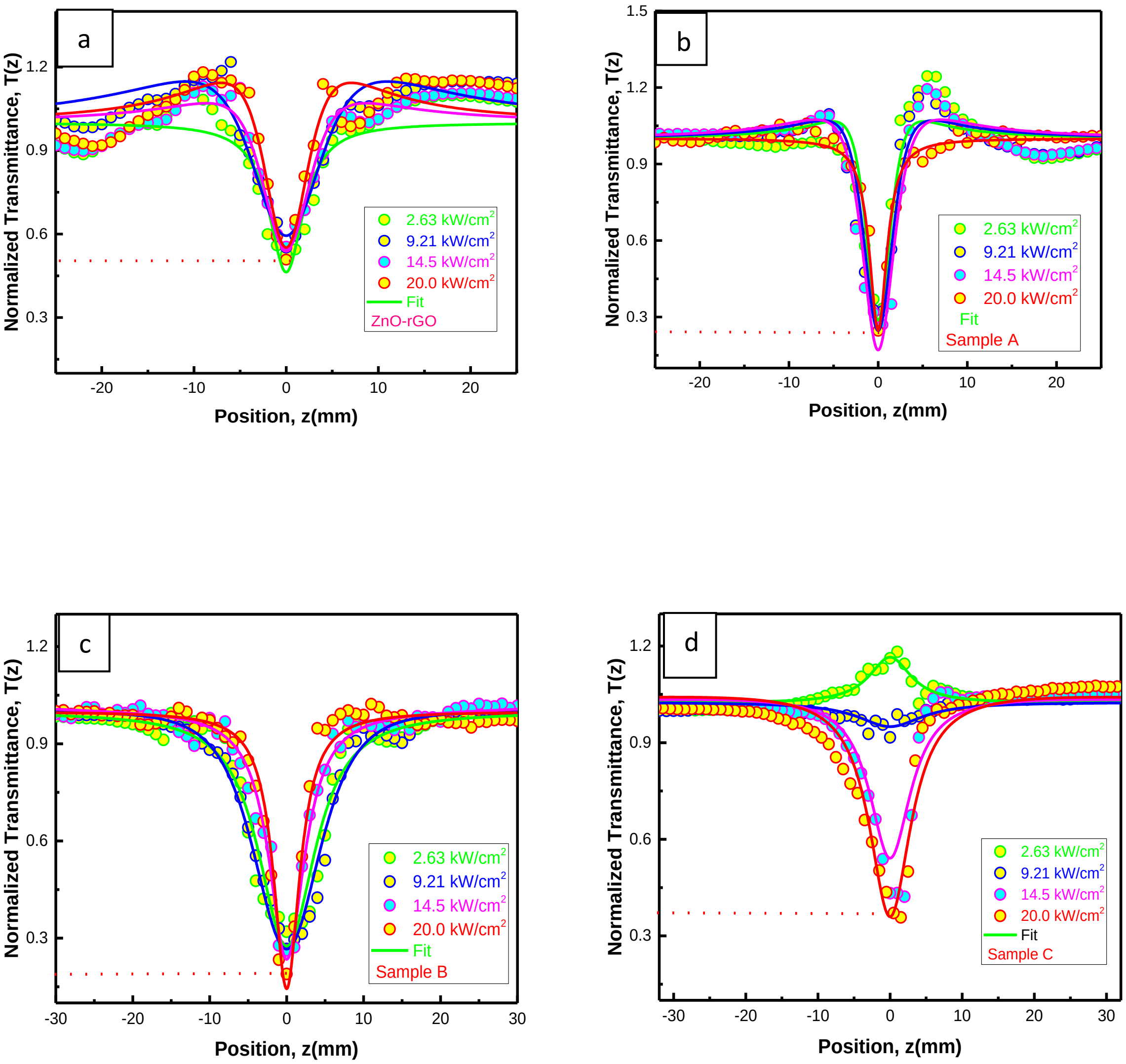

*Corresponding Author: kamal@du.ac.bd; pulak2021@du.ac.bd

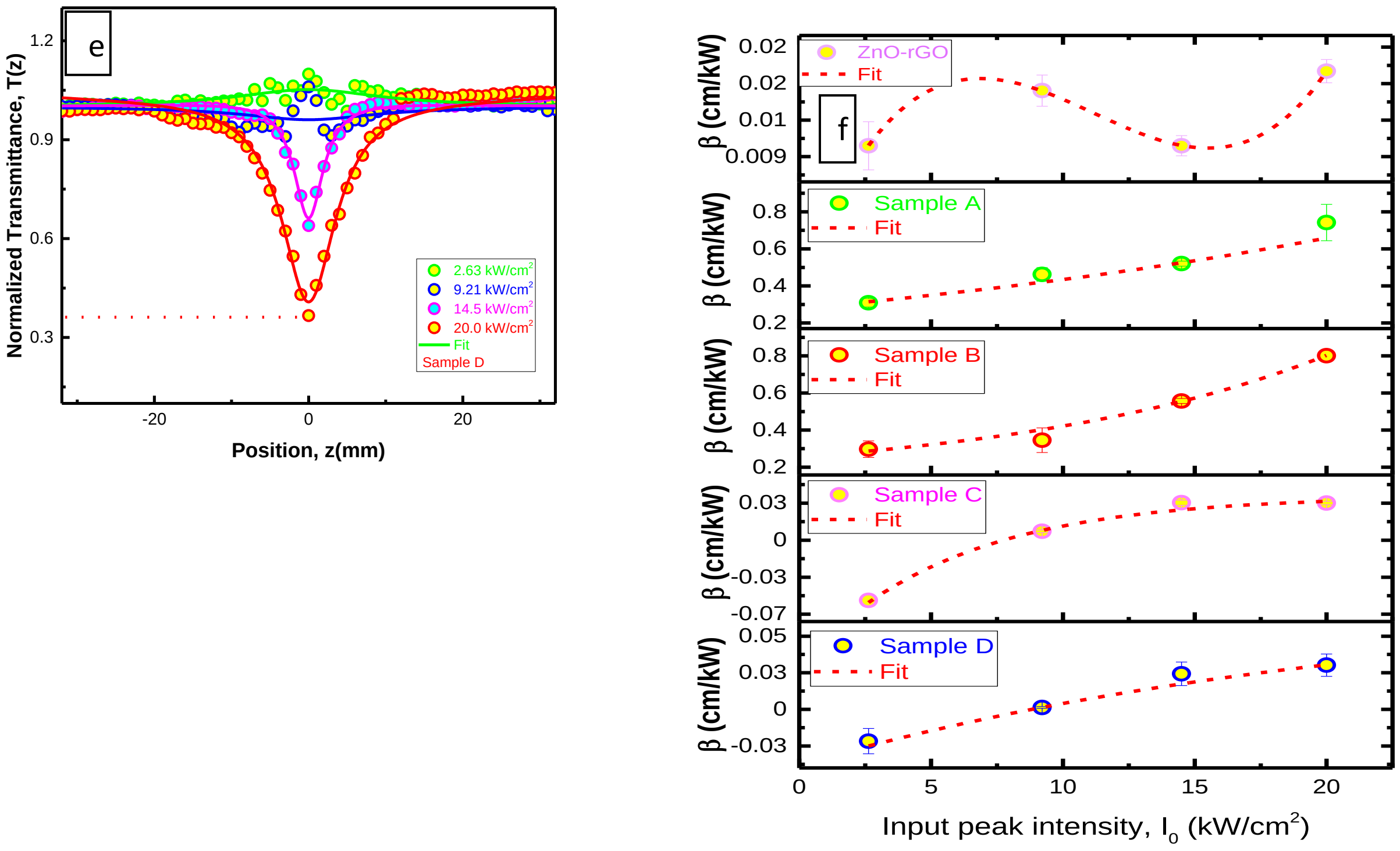

**Figure 13: Intensity-dependent OA Z-scan results of (a) ZnO-rGO, (b) Sample A, (c) Sample B, (d) Sample C, and (e) Sample D; (f) calculated β vs. input intensity fitted for all the samples.**

After that, a systematic evolution of nonlinear absorption is observed upon Nd doping in ZnO–rGO, which correlates strongly with structural disorder, defect density, and band gap modulation. UV–Vis’s analysis shows progressive band gap narrowing from 3.06 eV in sample A to 2.57 eV in sample D. This reduction is consistent with the introduction of Nd-induced 4f states and oxygen-vacancy-related defect levels, which generate intermediate electronic states within the band gap and enhance sub-band-gap optical absorption. Figure 13(b) presents the intensity-dependent open-aperture (OA) Z-scan curves, which exhibit prominent RSA effects that may be attributed to structural distortions inducing additional defect states. The NLO response of sample A (Eg = 3.06 eV) is dominated by RSA, with weak competition from SA at low incident intensities. This behavior may originate from a moderate defect density and the partial filling of localized states under laser excitation. As the incident continuous-wave (CW) intensity increases, the thermally assisted population of Nd-induced intermediate states and enhanced ESA contribute to a stronger RSA response. The gradual increase in nonlinear absorption with increasing intensity confirms the dominant role of defect-assisted ESA in the NLO response. The modulation depth at the maximum intensity is approximately 23.8%. At the maximum intensity of 20.0 kW/cm$^2$, the SA contribution becomes negligible, while RSA becomes more pronounced due to enhanced ESA and thermally induced TPA. On the other hand, Figure 13c shows the open-aperture (OA) Z-scan curves of sample B (Eg = 2.95 eV), which exhibits a maximum modulation depth of approximately ~18.7%. The OA Z-scan traces display a highly symmetric valley-shaped profile without any noticeable humps. The solid theoretical fitting curves indicate that the nonlinear absorption is predominantly governed by RSA arising from ESA, with no observable contribution from SA. As the incident intensity varies, the modulation depth remains relatively stable, whereas the nonlinear absorption coefficient increases significantly. Notably, the nonlinear absorption coefficient of this sample exhibits an enhancement of nearly one order of magnitude compared with that of ZnO–rGO. This optimal response is attributed to a balanced combination of defect density, carrier lifetime, and interfacial electronic coupling [77]. At this doping level, Nd-induced mid-gap states efficiently facilitate sequential TPA, while rGO promotes rapid charge separation and suppresses charge-carrier recombination. Consequently, the system operates in a regime where ESA and free-carrier absorption are enhanced, resulting in a strongly RSA-dominated NLO response under continuous-wave (CW) excitation. Moreover, Figures 13(d) and 13(e) show the intensity-dependent open-aperture (OA) Z-scan curves and their corresponding theoretical fits. With increasing incident intensity, RSA becomes increasingly dominant, whereas SA prevails at lower intensities. This behavior differs from that observed in samples A and B. At the maximum incident intensity, the modulation depths of samples C and D are approximately $\sim 36.4\%$ and $\sim 36.7\%$, respectively. At low intensities, noticeable SA is observed due to the partial saturation of defect states, while thermally assisted ESA becomes dominant at higher intensities [85]. The SA behavior is attributed to ground-state bleaching and the filling of localized defect states, whereas RSA arises from thermally activated ESA and free-carrier absorption under high continuous-wave (CW) excitation [84,86]. The reduced nonlinear efficiency compared to the 0.4% sample further indicates that defect clustering and enhanced carrier recombination limit the effective excited-state population at high doping levels.

*Corresponding Author: kamal@du.ac.bd; pulak2021@du.ac.bd

**Table 2: The calculated nonlinear absorption coefficient (β), saturation intensity ($I_{sat}$) from the theoretical fitting, and optical limiting parameters at 650 nm**

| Sample | $I_0 (kW/cm^2)$ | $\beta \, (\frac{cm}{kW})$ | $I_{sat} (kW/cm^2)$ | $I_{th} (kW/cm^2)$ | $I_{on} (kW/cm^2)$ |
| --- | --- | --- | --- | --- | --- |
| **ZnO-rGO** | 2.63 | 0.0108 ± 0.0031 | 4.14 ± 0.789 | 20.03 ± 0.67 | 8.84669 |
| | 9.21 | 0.0179 ± 0.0020 | 48.26 ± 0.175 | | |
| | 14.5 | 0.0108 ± 0.0013 | 82.80 ± 1.184 | | |
| | 20.0 | 0.0204 ± 0.0015 | 29.87 ± 0.420 | | |
| **Sample A** | 2.63 | 0.3095 ± 0.0230 | 30.98 ± 0.115 | 18.48 ± 0.46 | 4.53649 |
| | 9.21 | 0.4624 ± 0.0369 | 15.19 ± 0.192 | | |
| | 14.5 | 0.5203 ± 0.0132 | 6.31 ± 0.691 | | |
| | 20.0 | 0.7421 ± 0.0984 | 121.45 ± 3.622 | | |
| **Sample B** | 2.63 | 0.2821 ± 0.0423 | 37.52 ± 2.411 | 4.44 ± 0.02 | 0.40391 |
| | 9.21 | 0.3281 ± 0.0627 | 27.14 ± 0.639 | | |
| | 14.5 | 0.5291 ± 0.0129 | 0.06 ± 0.007 | | |
| | 20.0 | 0.7608 ± 0.0280 | 88.62 ± 1.216 | | |
| **Sample C** | 2.63 | -0.0537 ± 0.0052 | 0.06 ± 0.007 | 12.41 ± 0.93 | 0.42554 |
| | 9.21 | 0.0079 ± 0.0012 | 0.04 ± 0.009 | | |
| | 14.5 | 0.0334 ± 0.0023 | 0.05 ± 0.106 | | |
| | 20.0 | 0.0331 ± 0.0015 | 0.06 ± 0.003 | | |
| **Sample D** | 2.63 | -0.0217 ± 0.0086 | 141.47± 1.622 | 11.83 ± 0.16 | 0.50188 |
| | 9.21 | 0.0013 ± 0.0006 | 113.06 ± 1.305 | | |
| | 14.5 | 0.0243 ± 0.0080 | 0.30 ± 0.370 | | |

*Corresponding Author: kamal@du.ac.bd; pulak2021@du.ac.bd

| | | | | |
| --- | --- | --- | --- | --- |
| | 20.0 | 0.0302 ± 0.0076 | 0.09 ± 0.005 | |

The experimentally observed NLO behavior is strongly supported by DFT calculations. The DFT-derived electronic density of states (DOS) shows that pristine ZnO possesses a wide and clean band gap with well-separated valence and conduction bands. The rigorous physical mechanisms are explained in the following section 3.6.3.

### 3.6.3 Proposed mechanism

The computed electronic band structures and partial density of states (PDOS) for rGO, ZnO-rGO, and Nd-doped ZnO-rGO are illustrated in Figure 14a-f. The band gap of rGO is determined to be 0.79 eV, as shown in Figure 14a, which is lower than the experimental value. This is due to the established understanding that, typically, DFT computations employing GGA often underestimate the band gap relative to the experimental measurement [77]. The PDOS graphs as a function of energy $(E - E_F)$, with the vertical dashed line indicating the Fermi level energy $E_F$, offer insights into the electronic state distribution. The PDOS analysis reveals that the contributions to both the valence band and conduction band originate exclusively from the C-2p and O-2p orbitals, as illustrated in Figure 14b. We employed DFT+U to determine the band gap of pure ZnO before assessing the band gap of hetero ZnO-rGO. The band gap was determined to be 1.99 eV, with a Hubbard U value of 8 eV employed to enhance the accuracy of the band gap approximation Figure 14g. In pure ZnO, the valence band is predominantly composed of Zn-3d, 2p, and O-2p states, while the conduction band is formed primarily from Zn-4s and O-2p states. The hybridization between Zn-4s, O-2p, and C-2p enhances the band gap for the heterostructure, and it is almost 1.21 eV [87], Figure 14c. Upon careful examination of Figure 14d, it is evident that there is no electronic state of Zn within the energy range of (0-2) eV. Following the doping of Nd at the Zn site, the Fermi energy level shifted towards the conduction band as illustrated in Figure 14e, and the band gap reduced to 1.10 eV; additionally, ZnO demonstrated a comprehensive increase in states at the Fermi level as seen in Figure 14f. To understand the reasons for this, we also calculate the PDOS for Nd in Figure 14h. Nd has localized density of states peaks consisting of the Nd-5d state that appear close to the Fermi level. This indicates that doping with Nd creates more defect states and enhances the charge transfer, which reduces the band gap. This explains the observed decrease in the band gap, and the presence of Nd greatly increases the probability that an electron will jump from the valence band to defect states and from defect states to the conduction band, thereby amplifying the RSA effect and supporting our experimental findings.

Overall, the excellent agreement between OA Z-scan measurements, UV–Vis band gap evolution, Raman disorder analysis, FTIR functional group identification, and DFT electronic structure calculations establishes a consistent structure–defect–electronic–nonlinearity relationship. These results demonstrate that controlled Nd doping combined with rGO integration provides an effective strategy for engineering tunable nonlinear optical materials under continuous-wave excitation, with potential applications in optical limiting, photonic switching, and laser protection devices.

*Corresponding Author: kamal@du.ac.bd; pulak2021@du.ac.bd

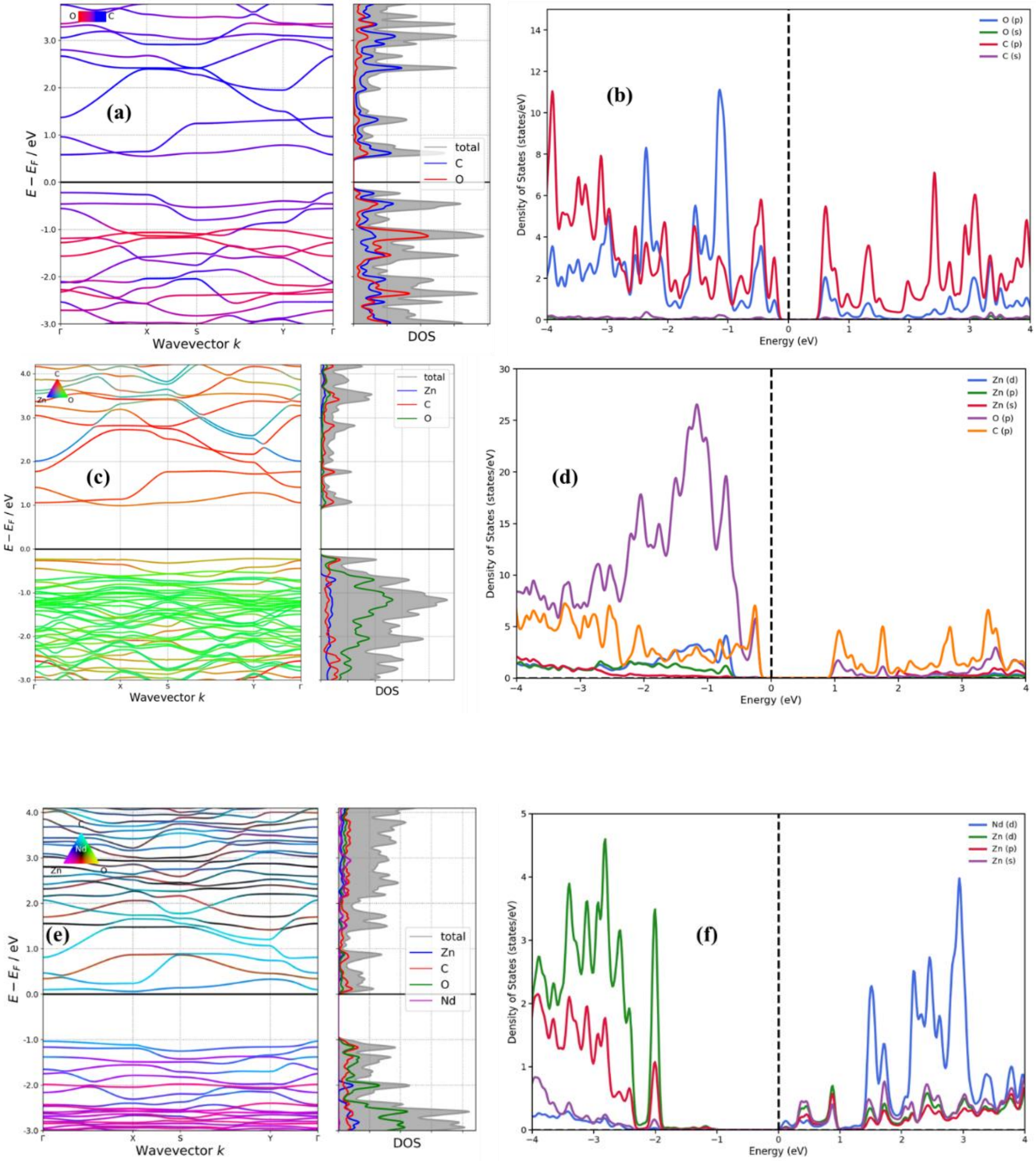

*Corresponding Author: kamal@du.ac.bd; pulak2021@du.ac.bd

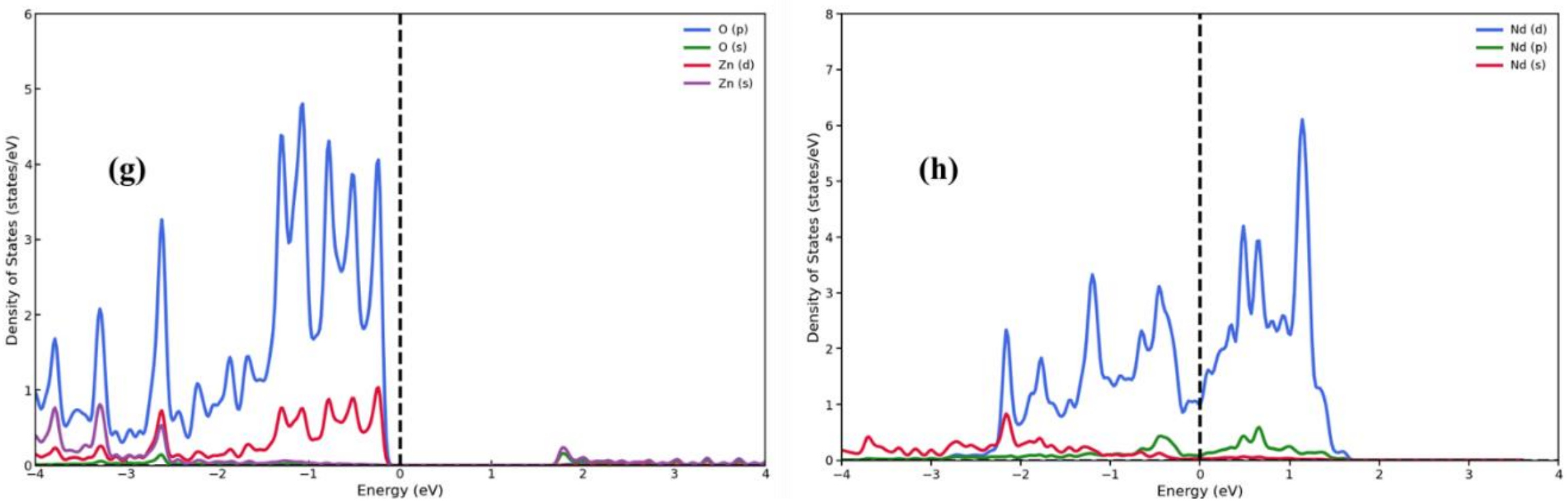

**Figure 14:(a) Band structure of rGO, (b) PDOS of rGO, (c) Band structure of ZnO-rGO, (d) PDOS of ZnO-rGO, (e) Nd Dopped ZnO-rGO, (f) PDOS only (Zn and Nd), (g) PDOS of ZnO and (h) PDOS of Nd.**

As shown in Figure 13f, the effective nonlinear absorption coefficient $\beta$ increases with on-axis input intensity $I_0$, which is inconsistent with pure simultaneous TPA, for which β is intensity-independent. Moreover, the measured $\beta$ is several orders of magnitude larger than typical TPA coefficients, and the CW excitation intensities are far below those required for appreciable TPA. We therefore attribute the RSA to cumulative processes, primarily ESA via defect and interfacial states in the ZnO–rGO composite, with possible thermally induced contributions. The ESA process is strongly influenced by the intrinsic defects and electronic band structure of the hybrid materials [40]. In addition, UV–Vis analysis reveals that the optical bandgap energy $E_g$ of all samples exceeds the excitation photon energy $(h\upsilon = 1.91\ eV)$,thereby satisfying the condition $E_g/2 \leq h\upsilon \leq E_g$, which is essential for the occurrence of TPA.

The physical mechanisms responsible for the nonlinear absorption behavior are illustrated schematically in Figure 15a–c. For pristine ZnO, although the optical bandgap is approximately 3.60 eV, direct TPA through virtual intermediate states is energetically possible. However, no noticeable nonlinear absorption is observed in the open-aperture (OA) Z-scan measurements. This may be attributed to the insufficient density of defect states within the forbidden bandgap, which limits the contribution of ESA or sequential TPA. Since ESA is generally more prominent in the continuous-wave (CW) regime due to thermal effects, the relatively low concentration of oxygen vacancies in ZnO may also be insufficient to produce a significant ESA contribution, as illustrated in Figure 15a. In contrast, ZnO–rGO exhibits a noticeable RSA response accompanied by a small SA contribution. Furthermore, the nonlinear absorption coefficient gradually increases with increasing input peak intensity. This behavior suggests that the dominant RSA mechanism originates from ESA or sequential TPA rather than direct TPA. The enhanced ESA response can be attributed to the introduction of additional defect states associated with the delocalized electronic states of rGO and oxygen vacancies in ZnO. In this hybrid system, the difference in the Fermi levels of ZnO and rGO facilitates interfacial charge transfer from ZnO to rGO, thereby promoting charge redistribution and further enhancing the ESA process, as illustrated in Figure 15(b). Furthermore, in $Nd^{3+}$-doped ZnO–rGO nanocomposites, the incorporation of $Nd^{3+}$ introduces additional localized Nd 4f/5d electronic states, which further enhance the nonlinear absorption response. DFT calculations reveal localized density-of-states (DOS) peaks associated with Nd 5d states near the Fermi level. These orbital contributions are further supported by the experimental XPS results. Moreover, UV–Vis analysis reveals a gradual reduction in the optical bandgap with increasing Nd concentration, which can be attributed to the formation of localized defect or trap states within the bandgap. Consequently, the increased density of accessible intermediate states facilitates the ESA process and enhances the overall nonlinear absorption response. The significant contribution of ESA in the $Nd^{3+}$-doped ZnO–rGO nanocomposites is schematically illustrated in Figure 15(c).

Among the investigated samples, A and B exhibit a pronounced ESA response in their normalized transmittance profiles, whereas samples C and D show comparatively weaker ESA contributions. Moreover, samples C and D exhibit intensity-dependent RSA and SA behaviors, which can be attributed to the dominance of ESA at higher input intensities and Pauli blocking or ground-state bleaching at lower intensity regimes. In samples C and D, this behavior may originate from the presence of suitable defect states and favorable band alignment, which facilitate interfacial charge transfer and sequential TPA processes. At lower input intensities, the smaller ESA cross-section compared with the ground-state absorption cross-section favors SA behavior, whereas at higher intensities, the enhanced ESA contribution leads to RSA [27].

*Corresponding Author: kamal@du.ac.bd; pulak2021@du.ac.bd

In sample A, the nonlinear absorption behavior is predominantly governed by RSA rather than SA, indicating a strong ESA contribution. The positive values of the nonlinear absorption coefficient $(\beta)$ further support the dominance of RSA. This behavior suggests that the ESA cross-section is greater than the ground-state absorption cross-section, with thermally assisted sequential TPA potentially contributing to the enhanced nonlinear absorption response. In contrast, sample B exhibits the strongest RSA response, with no noticeable SA contribution over the investigated intensity range. The enhanced RSA behavior can be attributed to the formation of an optimal concentration and distribution of defect and trap states within the forbidden bandgap, which facilitates the ESA process. To understand the origin of this enhanced defect-mediated nonlinear absorption in sample B compared with the other samples, it is essential to correlate its structural, vibrational, and electronic properties. The Raman spectra reveal that the characteristic ZnO vibrational modes in sample B exhibit noticeable peak broadening and frequency shifts, suggesting lattice distortion associated with $Nd^{3+}$ incorporation. Furthermore, the appearance of additional prominent Raman peaks at 223, 735, and 886 $cm^{-1}$ provides further evidence of structural disorder, defect formation, and possible additional vibrational modes compared with the other samples. These observations suggest that the combined effects of lattice distortion and interfacial interactions may promote the formation of an optimal defect-state distribution, thereby providing favorable conditions for the ESA mechanism. This interpretation is consistent with the XRD results, which reveal that sample B possesses the smallest crystallite size among the investigated samples. It is well established that the dislocation density $\delta$, commonly used as an indicator of structural imperfections in crystalline materials, is inversely proportional to the square of the crystallite size $D$, following the relation $(\delta = 1/D^2)$[11]. Therefore, the reduction in crystallite size with increasing dopant incorporation suggests an increase in the density of structural defects in the synthesized Nd-doped ZnO–rGO nanostructures. Furthermore, the substitution of $Zn^{2+}$ ions by relatively larger $Nd^{3+}$ ions can induce lattice expansion, accompanied by changes in the lattice parameters. This expansion may be associated with local lattice strain and modifications in the Zn–O bond length resulting from $Nd^{3+}$ incorporation. The resulting structural distortions can contribute to changes in the local bonding environment and electronic structure[11]. In addition, FTIR spectroscopy reveals two distinct phonon modes associated with Zn–O bonding, further supporting the presence of modified local bonding environments in the synthesized materials. Overall, the exceptionally strong nonlinear absorption response of sample B can be attributed to its favorable defect-state distribution and modified electronic structure, which facilitate interfacial charge transfer and enhance the ESA process.

The excellent agreement among the OA Z-scan measurements, UV–Vis-derived optical bandgap evolution, Raman-based structural disorder analysis, FTIR identification of vibrational modes, and DFT-derived electronic structure calculations establishes a consistent structure–defect–electronic structure–nonlinearity relationship. These findings demonstrate that controlled $Nd^{3+}$ doping, combined with rGO integration, provides an effective strategy for engineering NLO properties in hybrid nanostructures under continuous-wave excitation, with potential applications in optical limiting, photonic switching, and laser protection devices.

*Corresponding Author: kamal@du.ac.bd; pulak2021@du.ac.bd

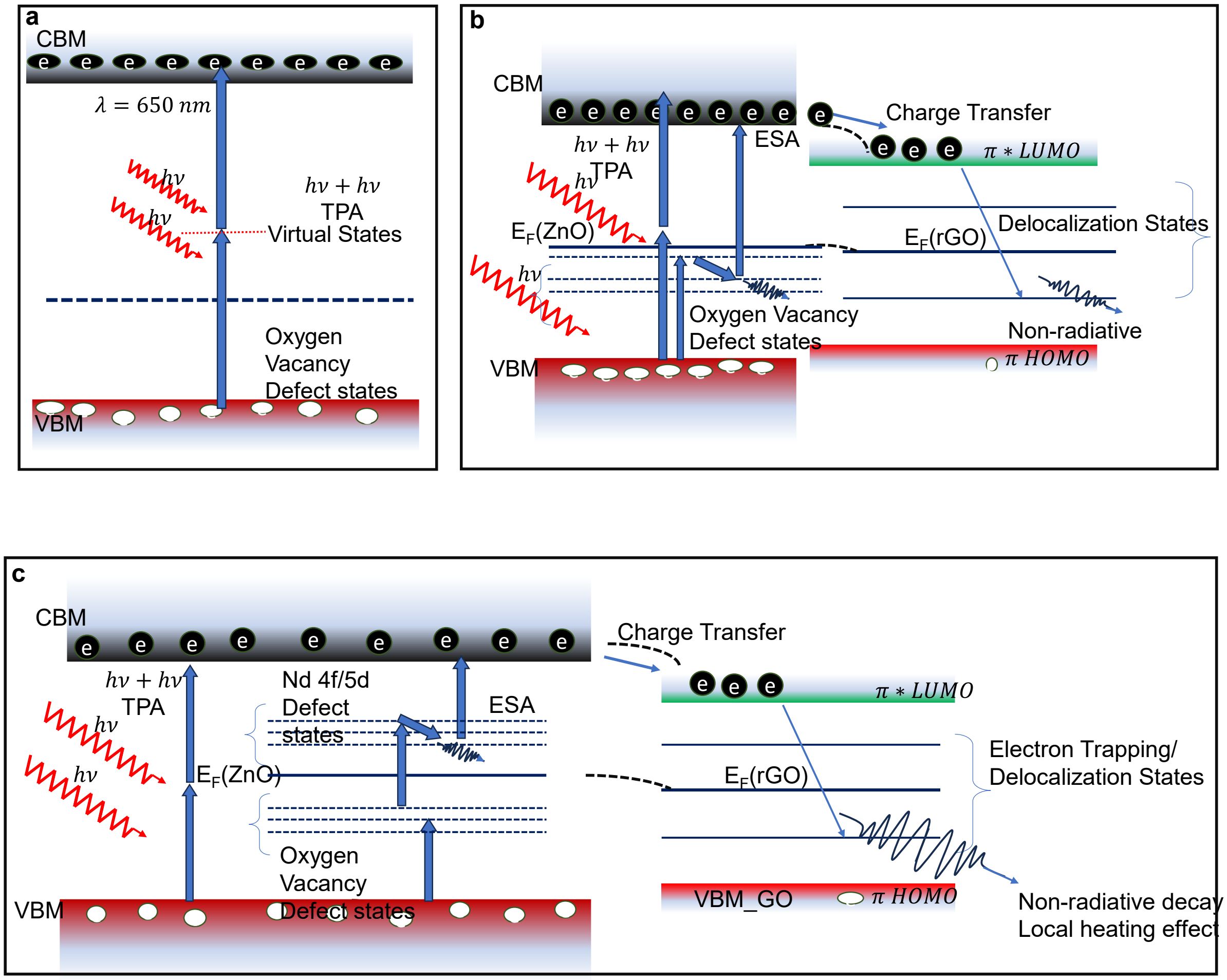

**Figure 15: Schematic diagram of the absorption mechanism in (a) ZnO, (b) ZnO-rGO, (c) Nd doped ZnO-rGO nanocomposites.**

### 3.7 Application as an optical limiter in the CW regime

To demonstrate the optical limiting (OL) behavior of all samples, the normalized transmittance is plotted as a function of the input pump intensity, up to a peak intensity of 20 $kW/cm^2$ for the incident laser operating at 650 nm. The corresponding plots are shown in **Figure *16***. To evaluate the OL characteristics, it is essential to investigate the strength of optical limiting using the onset threshold $I_{on}$ (the input intensity at which the normalized transmittance begins to diverge from its initial value). The optical limiting threshold ($I_{th}$) is an important parameter used to quantitatively evaluate the OL performance. It is defined as the input intensity at which the normalized transmittance decreases by 50% [26]. The evaluated parameters related to OL are summarized in Table 1. Among all the investigated samples, sample B exhibits the lowest onset threshold $I_{on}$ and OL threshold, indicating its superior OL performance and enhanced nonlinear absorption capability.

*Corresponding Author: kamal@du.ac.bd; pulak2021@du.ac.bd

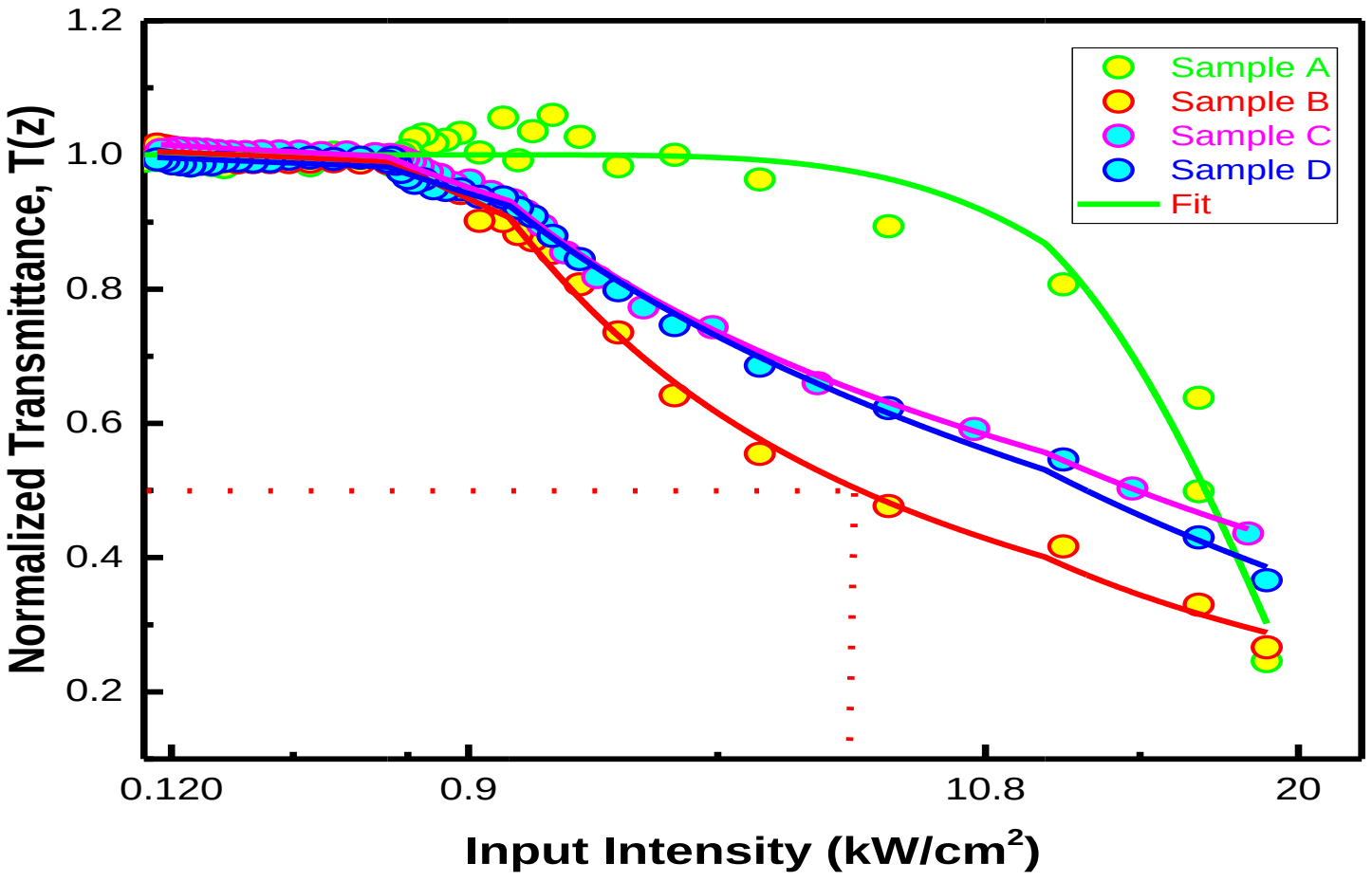

**Figure 16: Optical limiting performance of the samples**

Notably, an ideal optical limiter should have very low $I_{on}$, and $I_{th}$. From Table 2, it can be seen that these important device parameters are better than those of benchmark optical limiters, which makes our device an exceptionally good optical limiter. Among all the investigated samples, sample B exhibits the lowest onset threshold $I_{on}$ and OL threshold, indicating its superior OL performance and enhanced nonlinear absorption capability.

## 4. Conclusion

In this study, we demonstrated the third-order nonlinear absorption of ZnO and the process of enhancing its nonlinear absorption using Nd doping and rGO nanocomposites. To show this, we successfully prepared $Nd^{3+}$-doped ZnO–rGO nanocomposites with varying $Nd^{3+}$ doping concentrations and investigated the effects of doping on their morphological, structural, linear optical, and NLO properties. The NLO properties of the nanocomposites were investigated using the single-beam Z-scan technique. Furthermore, these properties were correlated with the linear optical absorption characteristics, while DFT calculations were employed to gain further insight into the nonlinear absorption mechanisms. XRD, Raman, XPS, and FTIR were employed to investigate the structural characteristics, defects, interlayer coupling, electronic states, and vibrational properties of the nanocomposites. Pure ZnO does not exhibit any nonlinear absorption, whereas ZnO–rGO exhibits moderate RSA characteristics in open-aperture (OA) Z-scan measurements. In contrast, the $Nd^{3+}$-doped ZnO–rGO nanocomposites exhibit pronounced intensity-dependent transitions between SA and RSA. Among the investigated samples, sample B exhibits the highest nonlinear absorption coefficient ($\beta$) and the lowest optical limiting threshold, which can be attributed to the optimal formation of defect states within the forbidden band gap. In samples C and D, the sign of the $\beta$ value changes at lower incident intensities due to the dominance of SA effects. Overall, $Nd^{3+}$ doping enhances the NLO interactions and optical limiting performance of the nanocomposites, making them promising candidates for applications in optical limiting devices and as saturable absorber materials in Q-switched and mode-locked solid-state and fiber lasers. The suitability of these materials for specific applications depends on their NLO characteristics and the $Nd^{3+}$ doping concentration.

**Acknowledgements:** We thank the Department of Physics, University of Dhaka, for its support. We are grateful to the Centre for Advanced Research in Sciences (CARS), University of Dhaka, and the Semiconductor Technology Research Centre (STRC), University of Dhaka, for providing experimental facilities. We also thank the Bangladesh University of Engineering and Technology (BUET) for valuable resources and assistance. We thank the Materials Science Division,

*Corresponding Author: kamal@du.ac.bd; pulak2021@du.ac.bd

Atomic Energy Centre, Dhaka, Bangladesh Atomic Energy Commission (BAEC), and the Bangladesh Council of Scientific and Industrial Research (BCSIR) for access to their experimental facilities. Finally, we thank the Bangladesh Research and Education Network (BdREN) for access to its server, which supported our computational study. The authors used Claude (Anthropic) to assist in preparing the Table of Contents graphic and in language editing of the manuscript. All AI-assisted content was reviewed and edited by the authors, who take full responsibility for the content of this publication.

**Conflicts of interest:** The authors have no conflicts to disclose.

**Data availability:** The datasets supporting this study are available from the corresponding author upon reasonable request. Any additional information required to reproduce the results can be provided by the authors upon request.

*Corresponding Author: kamal@du.ac.bd; pulak2021@du.ac.bd

*Corresponding Author: kamal@du.ac.bd; pulak2021@du.ac.bd

*Corresponding Author: kamal@du.ac.bd; pulak2021@du.ac.bd

*Corresponding Author: kamal@du.ac.bd; pulak2021@du.ac.bd

*Corresponding Author: kamal@du.ac.bd; pulak2021@du.ac.bd

*Corresponding Author: kamal@du.ac.bd; pulak2021@du.ac.bd